\documentclass[
aps,
nofootinbib,
superscriptaddress,
tightenlines,
notitlepage,
twocolumn,
showpacs,
floatfix,
]{revtex4-1}
\usepackage{amssymb,amsmath,bm,tensor,braket}
\usepackage[colorlinks]{hyperref}
\usepackage{graphicx}
\usepackage{dcolumn}
\usepackage{xcolor}
\usepackage{placeins}

\newcommand{\BIT}{\affiliation{School of Physics, Beijing Institute of Technology, Beijing, 100081, China}}
\newcommand{\PK}{\affiliation{Kavli Institute for Astronomy and Astrophysics, Peking University, Beijing 100871, China}}
\newcommand{\kiaa}{\affiliation{National Astronomical Observatories, Chinese Academy of Sciences, Beijing 100101, China}}

\begin{document}

\preprint{APS/123-QED}

\title{Gravitational Wave Echoes from Dyonic Black Holes in Non-Linear Electrodynamics}

\author{Chengye Yu}\email{chengyeyu1@hotmail.com}\BIT
\author{Sobhan Kazempour}\thanks{Corresponding author}\email{sobhan.kazempour1989@gmail.com}\BIT
\author{Sichun Sun}\thanks{Corresponding author}\email{sichunssun@gmail.com}\BIT
\author{Zhiqing He}\email{zhi-qing\_He@outlook.com}\BIT
\author{Han Wang}\email{han.wang.kiaa@pku.edu.cn}\PK
\author{Lijing Shao}\email{lshao@pku.edu.cn}\PK\kiaa

\begin{abstract}
We investigate gravitational wave echoes from a static, spherically symmetric dyonic black hole in Einstein gravity coupled to non-linear electrodynamics (NLED). Using linear perturbations of a scalar field, we find that there exists a parameter range for the magnetic charge, the NLED couplings, and the black hole mass for which the effective potential develops a double-peak structure (or a photon-sphere barrier bounded by an outer AdS potential wall in asymptotically AdS spacetimes) in the tortoise coordinate, forming a trapping region that generates gravitational-wave echoes. We then map the scalar perturbation to the gravitational-wave strain and evaluate the optimal signal-to-noise ratio (SNR) for the LIGO–Hanford, LIGO–Livingston, and Virgo detector network. Our results indicate that, for detector-frame masses in the range $(10-400)M_{\odot}$ and peak strains around $10^{-23}$--$10^{-21}$, the echo signal can yield appreciable network SNRs, suggesting that NLED-induced echoes provide a promising probe of strong-field corrections beyond Maxwell electrodynamics.
\end{abstract}

\maketitle

\section{Introduction}

The direct detection of gravitational waves (GWs) \cite{LIGOScientific:2016aoc, LIGOScientific:2018mvr, LIGOScientific:2020aai} from merging compact binaries by the LIGO and Virgo \cite{LIGOScientific:2016emj, lalsuite} detectors has opened a new era of observational astronomy and provided unprecedented opportunities to test gravity in the strong-field regime. The LISA, TaiJi and TianQin projects \cite{LISA:2017pwj, Hu2017, TianQin:2015yph} are specifically designed to conduct detailed observations of the low-frequency band gravitational waves. The post-merger phase, known as the ringdown \cite{Cardoso:2019mqo, McManus:2019ulj, Yoo:2025tzq, Ylla:2026ffv}, is characterized by the quasinormal modes (QNMs) \cite{Chen:2021gwy, Yu:2022yyv, Li:2014fka, Uktamov:2026zzd} of the final black hole. According to general relativity (GR), the QNM spectrum depends solely on the mass and angular momentum of the remnant black hole, as dictated by the no-hair theorem. Any deviation from this expectation would indicate physics beyond GR. One of the possible options for the violation of the described scenario is the appearance of echoes, smaller-amplitude pulses after the ringdown signal, generated by a reflecting structure near the horizon \cite{Cardoso:2017cqb, Bueno:2017hyj}.
Echoes appear when the spacetime geometry near the horizon deviates from the classical solution, namely from Schwarzschild/Kerr geometry, leading to the formation of an additional barrier that traps gravitational waves.

Gravitational-wave echoes \cite{Cardoso:2017cqb, Abedi:2016hgu} are delayed repeated signals produced by reflections in the near-horizon region or at an exotic compact object (ECO) surface. Their time delay is sensitive to the distance between the reflecting surface and the horizon/light-ring region, and may therefore probe Planck-scale corrections. Although no statistically significant echo evidence has yet been reported \cite{Maselli:2017tfq, Westerweck:2017hus, Tsang:2018uie, Nielsen:2018lkf}, echoes remain a promising signature of beyond-GR physics. They have been studied in wormholes \cite{Bueno:2017hyj}, compact objects \cite{Chen:2025jbf}, braneworld black holes \cite{Dey:2020pth}, anti-de Sitter (AdS) black holes \cite{Lin:2023qgd}, quantum black holes \cite{Saraswat:2019npa}, and various modified-gravity black holes \cite{Liu:2021aqh, Yang:2024rms, Tian:2025uvk}. 

Non-linear electrodynamics (NLED) is a natural extension of Maxwell theory in the strong-field regime. It arises in many contexts, including Born-Infeld theory, Euler-Heisenberg corrections, and as an effective description of quantum corrections to electromagnetism. This makes it an ideal model for studying black hole echoes. Born's original theory \cite{Born:1933qff} and Born-Infeld theory \cite{Born:1934gh} are prototypes of this class. Causal Einstein-NLED black holes \cite{Croney:2025cue} have at most two Killing horizons and fall into Schwarzschild-like, Reissner-Nordstr\"om-like, or naked timelike singularity phases, with four qualitative phase-diagram types\cite{1994CQGra..11.1469D, Bronnikov:2000vy, Bokulic:2022cyk, Croney:2025cue, Abe:2025vdj, Babaei-Aghbolagh:2025tim, Hale:2025ezt, Hale:2025urg}. More recently, NLED has not only been applied in string theory \cite{Gibbons:2000xe}, gauge/gravity duality \cite{Hartnoll:2007ih} and black hole thermodynamics \cite{Okyay:2021nnh}, but its application in anti-de Sitter (AdS) spacetime has also provided crucial insights for holographic superconductors and AdS/CFT correspondence \cite{Hartnoll:2008vx, Zhao:2012cn}.

At the same time, dyonic black holes with electric and magnetic charge have come to be recognized as an important class of spacetimes for probing the relationship between strong-gravity effects and quantum corrections to the electrodynamics \cite{Croney:2025cue}. Quasinormal mode analysis in such generalized spacetimes plays an important role in understanding their dynamical stability and spectroscopic signatures under the influence of perturbations \cite{Kala:2025kkm, Nomura:2021efi}. Notably, the non-linear coupling between the electromagnetic fields and the background metric might lead to a considerable deformation of the radial effective potentials characterizing these perturbations. In particular cases, such effects might result in the creation of specific potential barriers and local trapping zones outside the horizon \cite{Xin:2021zir, Guo:2022umh}. While the analysis of purely electric or magnetic NLED backgrounds is well developed, in the case of dyonic solutions, there are additional contributions and specific asymptotics that affect the propagation channel for the perturbations \cite{Gogoi:2026hlh}. It is thus natural to explore how these dyonic NLED effects translate into gravitational-wave echoes during the ringdown phase after the merger.

Fathi et al. computed the axial electromagnetic QNMs for static AdS black holes sourced by Pleba\'nski NLED and clarified how the NLED parameters modify the oscillation frequencies \cite{Fathi:2025jrk}. Studies of scattering properties have shown that NLED mainly alters the oscillation frequencies of perturbing fields while essentially preserving their damping behavior, indicating that such black holes remain linearly stable under scalar \cite{Ahmad:2026xug}, electromagnetic \cite{Li:2014fka}, and gravitational perturbations \cite{Uktamov:2026zzd}. Duran-Cabac\'es et al. studied a one-parameter family of black-bounce geometries interpolating between regular black holes and traversable wormholes and found that, in the no-horizon, multi-photon-sphere regime, a potential well forms and generates echoes \cite{Duran-Cabaces:2025sly}. Similarly, Sang et al. pointed out within the Einstein-NLED framework that multi-peaked effective potentials can give rise to echoes in scalar perturbations \cite{Sang:2022hng}. More notably, Melis et al. reported the consistent example of nonlinear echoes in Einstein-Maxwell-scalar theory, where the stable photon sphere of hairy black holes renders the effective potential multi-extremal, producing long-lived trapped modes in the QNM spectrum and echoes in the time domain \cite{Melis:2024kfr}. Shen et al., in a review on asymptotic QNMs, echoes, and black hole spectral instability, examined the deep connection between high-overtone asymptotics and echo phenomena, noting that tiny effective-potential deformations can significantly alter low-frequency modes and high overtones, leaving potentially observable imprints in gravitational-wave data \cite{Shen:2025yiy}.

It is worth pointing out that this class of NLED models offers a simple setting for a geometric perturbation.
The dyonic black hole solution of the Einstein theory of gravity in interaction with a general NLED theory has additional contributions to the metric function, proportional to $-2 a p^{4}/(5r^{6})$, where $a$ and $p$ are respectively the non-linear coupling and magnetic charge \cite{Croney:2025cue}.
These contributions modify the effective potential felt by the perturbations and may lead to a second peak near the horizon.
This paper aims to quantitatively study the described phenomenon and to find the corresponding echo waveforms, time delays, and frequencies of QNMs.

The paper is organized as follows. In Sec. \ref{sec. ii}, we present the background geometry of the dyonic NLED black hole. In Sec. \ref{sec. iii}, we derive the perturbation equations and the effective potential. Sec. \ref{sec. iv} describes the numerical methods, including the time-domain integration and the WKB approach. In Sec. \ref{sub:5}, we present the results for echoes and QNMs, including the time delay estimation. Sec. \ref{sub:6} discusses the detectability and parameter estimation, including the conversion to gravitational wave strain and SNR calculations. Finally, we conclude in Sec. \ref{sec:7}.

\section{Background geometry}\label{sec. ii}

\subsection{The nonlinear electromagnetic theory}\label{sec:ii.a}

The theory we consider is described by the action \cite{Croney:2025cue}

\begin{equation}\label{eq:action}
S = \frac{1}{16\pi}\int d^4x\,\sqrt{-g} \left(R - 2\Lambda - F + aF^2 + bG^2\right),
\end{equation}

with $R$ the Ricci scalar, $\Lambda$ the cosmological constant, and $a$, $b$ the couplings of the two nonlinear corrections. The electromagnetic field strength enters through the invariants

\begin{equation}\label{eq:invariants} 
F \equiv F_{\mu\nu}F^{\mu\nu}, \qquad G \equiv F_{\mu\nu}\tilde{F}^{\mu\nu},
\end{equation}

where $\tilde{F}^{\mu\nu}=\tfrac{1}{2}\epsilon^{\mu\nu\rho\sigma}F_{\rho\sigma}$ is the dual field strength. The two quadratic terms are the leading nonlinearities in the weak-field expansion of a generic Lagrangian $\mathcal{L}(F,G)$ that is analytic at the origin. Both the Euler--Heisenberg action of QED and the weak-field limit of Born--Infeld theory can be cast in this form, with specific values of $a$ and $b$; a linear term in $G$ is excluded because it is a total derivative and does not contribute to the field equations.

Varying Eq.~\eqref{eq:action} with respect to the metric and the gauge field gives the Einstein and nonlinear Maxwell equations. For a static, spherically symmetric ansatz, the latter reduces to an algebraic equation for the radial electric field $F_{rt}$, which is quoted in Eq.~\eqref{cubic} below. Once this equation is solved, the $(t,t)$ component of the Einstein equations can be integrated to give the metric function $f(r)$ of Eq.~\eqref{f-full}. The full derivation, together with the energy conditions that constrain the couplings, is given in Ref.~\cite{Croney:2025cue}; here we recall only what is needed for the perturbation analysis.
Two constraints on the couplings are relevant below. The dominant energy condition, discussed in detail in Ref.~\cite{Croney:2025cue}, factorises into $aF^{2}+bG^{2}\ge 0$ and is therefore guaranteed for $a,b \ge 0$. The magnitudes are further constrained by the requirement that the nonlinear corrections remain subdominant in the weak-field regime; for the numerical examples we take $\bar{a}\sim10^{-4}$--$10^{-2}$, $\bar{b}\sim10^{-3}$--$10^{-2}$, and $\bar{p},\bar{q}\sim 0.05$--$0.2$, which we refer to as the perturbative window. The double-peak structure in the effective potential that we exploit in Sec.~\ref{sub:5}, however, requires the $r^{-6}$ correction to be sizeable near the horizon. We therefore use representative parameter sets drawn from across and beyond the perturbative window. The two sets that frame the analysis are a moderate-coupling AdS example with $\bar{p}=\bar{q}=0.5$, $\bar{a}=0.05$, $\bar{b}=0.05$, $\bar{\Lambda}=-0.1$ (shown in Fig.~\ref{Fig56}), and a strong-field example with $\bar{p}=1.02$, $\bar{q}=0$, $\bar{a}=0.076$, $\bar{b}=0$, $\bar{\Lambda}=0$; additional sets with $\bar{a}=0.005$ and $\bar{b}=0.01$ are used in Figs.~\ref{fig:potentials} and~\ref{Fig7_10} to illustrate the parameter dependence. The strong-field set is chosen to make the secondary peak pronounced; it lies outside the perturbative window and is not used to constrain the NLED couplings.

These values are adopted deliberately, for two reasons. First, the correction to the metric function scales as $\bar{a}\bar{p}^{4}$; within the strict perturbative window the resulting secondary barrier has a negligible reflection coefficient, and the echoes it produces are orders of magnitude below the primary ringdown and observationally unresolvable. Second, the purpose of Sec.~\ref{sub:5} and Sec.~\ref{Sec6B} is to demonstrate the physical mechanism of NLED-induced echoes and to assess their detectability when the $r^{-6}$ geometric correction is substantial, not to place quantitative bounds on $\bar{a}$ and $\bar{b}$. In the parameter sets used below, the ratio of the NLED correction to the Maxwell term at the secondary peak of the effective potential, $2\bar{a}\bar{p}^{2}/(5\bar{r}_{\mathrm{peak}}^{4})$, remains below $0.1$. Higher-order terms in the effective expansion are not computed here; retaining only the leading terms is a technically natural choice for an EFT, while we use the stronger-coupling parameter sets to obtain the waveform templates without imposing the perturbative bounds. In the magnetic case, the horizon-existence bound $p^{2}<27a/2$ \cite{Croney:2025cue} is also violated ($p^{2}/a\simeq 13.7>13.5$); the existence of an event horizon for $m=1$ is verified numerically for this set, but a horizon is not guaranteed for arbitrary mass.

\subsection{Metric and horizons}\label{sec:ii.b}

The line element of the static, spherically symmetric solution reads \cite{Croney:2025cue}

\begin{equation}\label{metric}
ds^{2} = -f(r)\,dt^{2} + \frac{dr^{2}}{f(r)} + r^{2}\big(d\theta^{2}+\sin^{2}\theta\,d\phi^{2}\big),
\end{equation}
where the metric function $f(r)$ is given by \cite{Croney:2025cue},

\begin{eqnarray}\label{f-full}
f(r) = 1 - \frac{2m}{r} - \frac{\Lambda r^{2}}{3} + \frac{p^{2}}{r^{2}} - \frac{2ap^{4}}{5r^{6}} \nonumber\\
+ \frac{1}{2r}\int^{r} dr' \Big[\big(r'^{2}+\frac{4p^{2}}{r'^{2}}(2b-a)\big)F_{rt}^{2} - 3qF_{rt}\Big].
\end{eqnarray}

Here $m$ is the black hole mass, $p$ and $q$ are the magnetic and electric charges.  
The field strength component $F_{rt}$ satisfies the cubic equation,

\begin{equation}\label{cubic}
4aF_{rt}^{3} + \Big(1+\frac{4p^{2}}{r^{4}}(2b-a)\Big)F_{rt} - \frac{q}{r^{2}} = 0.
\end{equation}

This metric contains the characteristic $r^{-6}$ term that becomes dominant near the horizon when $a$ and $p$ are non‑zero.   It will be the basis for all subsequent calculations. For convenience, we introduce dimensionless quantities by scaling with the mass:

\begin{eqnarray}
\bar{r} = \frac{r}{m},\quad
\bar{\Lambda} = \Lambda m^{2},\quad
\bar{L} = \frac{L}{m},\quad
\bar{a} = \frac{a}{m^{2}},\nonumber\\
\bar{b} = \frac{b}{m^{2}},\quad
\bar{q} = \frac{q}{m},\quad
\bar{p} = \frac{p}{m}.
\end{eqnarray}

In these variables, all equations of motion become independent of the overall mass scale $m$. In the following, we set $m = 1$ (i.e., work in units of the black hole mass), so that the dimensionless quantities $\bar{r}, \bar{L}, \bar{a}, \bar{b}, \bar{q}, \bar{p}$, and $\bar{\Lambda}$ completely determine the dynamics. Physical observables for an astrophysical black hole of mass $m_{\rm phys}$ are recovered by multiplying the dimensionless results by the appropriate powers of $m_{\rm phys}$.

The horizons are obtained by solving $f(r)=0$.  
Depending on the values of the parameters, the function can have one, two, or no zeros; we focus on parameter regions where at least one (outer) event horizon exists.
Throughout this work, we restrict ourselves to parameter sets that satisfy the dominant energy condition outside the event horizon, following the analysis of Ref.~\cite{Croney:2025cue}. All parameter sets used in the numerical analysis below satisfy this condition.

\section{PERTURBATIONS AND THE EFFECTIVE POTENTIAL}\label{sec. iii}

Linear perturbations on a black hole background are now considered.
For the sake of simplicity, the study is restricted to a massless scalar field $\Phi(t,r,\theta,\phi)$; however, the properties remain similar for gravitational perturbations, as the effective potential has an equivalent barrier. The scalar field acts as an effective representation of the gravitational perturbation; in other words, the effective potential of the scalar field is qualitatively similar to the potentials of Regge-Wheeler and Zerilli for axial and polar gravitational perturbations, respectively.
The field satisfies the Klein-Gordon equation

\begin{eqnarray}\label{Eq 3-1}
\Box\Phi = \frac{1}{\sqrt{-g}}\partial_{\mu}\big(g^{\mu\nu}\sqrt{-g}\,\partial_{\nu}\Phi\big)=0.
\end{eqnarray}

Separating variables as  

\begin{eqnarray}\label{Eq 3-2}
\Phi(t,r,\theta,\phi)=\sum_{\ell,m}\frac{\Psi(t,r)}{r}\,Y_{\ell m}(\theta,\phi),
\end{eqnarray}
where $Y_{\ell, m}(\theta , \phi)$ is the spherical harmonics function, in which $\ell$ is angular momentum and $m$ is azimuthal number.

In the following, we substitute Eq. (\ref{Eq 3-2}) into Eq. (\ref{Eq 3-1}), so we obtain the radial equation as below,

\begin{eqnarray}
&& -\frac{\partial^{2} \Psi(t, r)}{\partial t^{2}} + f(r)^{2} \frac{\partial^{2} \Psi(t, r)}{\partial r^{2}} + f(r) f'(r) \frac{\partial \Psi(t, r)}{\partial r} \nonumber\\
&& - \left( \frac{f(r) f'(r)}{r} + \frac{f(r) \ell(\ell+1)}{r^{2}} \right) \Psi(t, r) = 0.
\label{eq:radial}
\end{eqnarray}

We should pay attention to the coordinate $r_{*}$ that could be defined analogously to the tortoise coordinate of a black hole,
\begin{eqnarray}\label{tor}
\frac{dr_{*}}{dr}= \frac{1}{f(r)},
\end{eqnarray}

\noindent we obtain the wave equation  
\begin{eqnarray}\label{Eq 3-5}
\frac{\partial^{2} \Psi(t, r)}{\partial r_{*}^{2}} - \frac{\partial^{2}\Psi(t, r)}{\partial t^{2}} - V(r) \Psi(t, r) = 0,
\end{eqnarray}

\noindent where the effective potential $V(r)$ is given by  
\begin{eqnarray}\label{Eq3-6}
V(r)=f(r)\,\frac{\ell(\ell+1)}{r^{2}} + \frac{1}{2r}\,\frac{d}{dr}f(r)^{2} \nonumber\\ = f(r) \left( \frac{\ell(\ell+1)}{r^{2}} + \frac{f'(r)}{r} \right).
\end{eqnarray}

In the frequency domain, Eq.~(\ref{Eq 3-5}) becomes  
\begin{eqnarray}\label{Eq 3-7}
\frac{d^{2} \Psi(\omega, r_{*})}{d r_{*}^{2}} - ( \omega^{2} - V(r)) \Psi(\omega, r_{*}) = 0.
\end{eqnarray}

In this spacetime, the boundary conditions for QNMs require purely ingoing waves at the event horizon ($r = r_{h}$) and purely outgoing waves at spatial infinity,
\begin{eqnarray}
&&\Psi \varpropto  e^{-i \omega r_{*}}, \qquad r_{*}\longrightarrow - \infty, \nonumber\\
&&\Psi \varpropto  e^{i \omega r_{*}}, \qquad r_{*}\longrightarrow + \infty.
\end{eqnarray}

The numerical evaluation of Eq.~(\ref{Eq 3-5}) in the time domain and the determination of QNM frequencies using the WKB approach shall be addressed in Sec.~\ref{subsec:WKB}.
The effective potential $V(r)$ of the black hole usually possesses a double-peak behavior if the NLED corrections are large enough,  which suggests that echoes may arise in the ringdown phase \cite{Xin:2021zir, Guo:2022umh}. 
We shall investigate this behavior in more detail in the forthcoming sections.

\begin{figure*}[!htbp]
\centering
\begin{tabular}{@{}c@{\hspace{0.015\textwidth}}c@{}}
\includegraphics[width=0.465\textwidth]{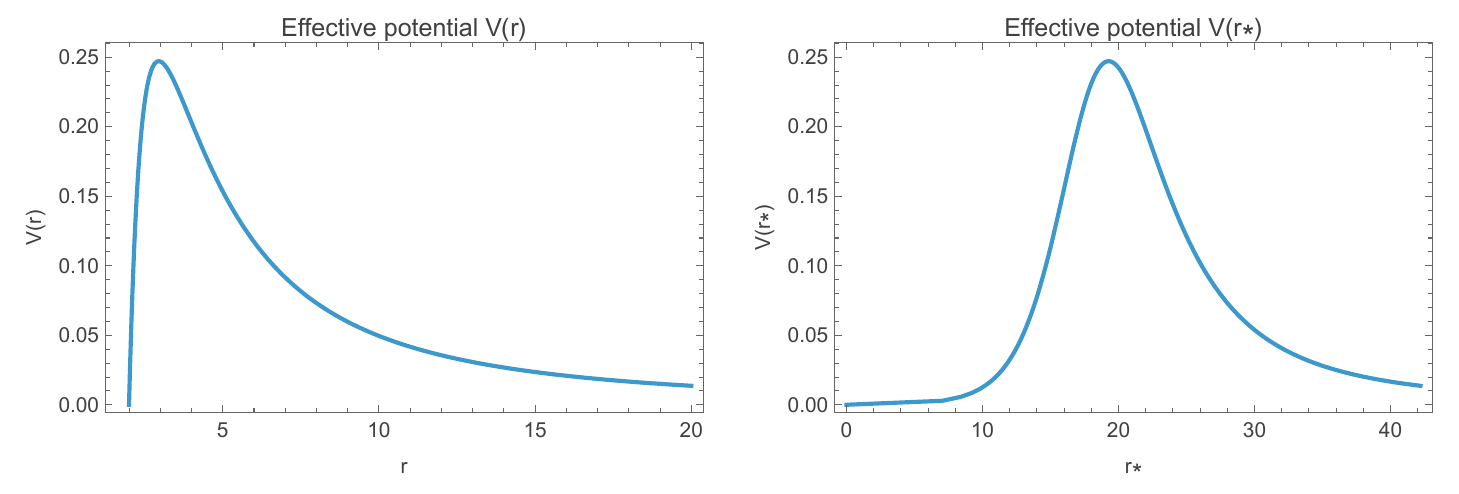} &
\includegraphics[width=0.465\textwidth]{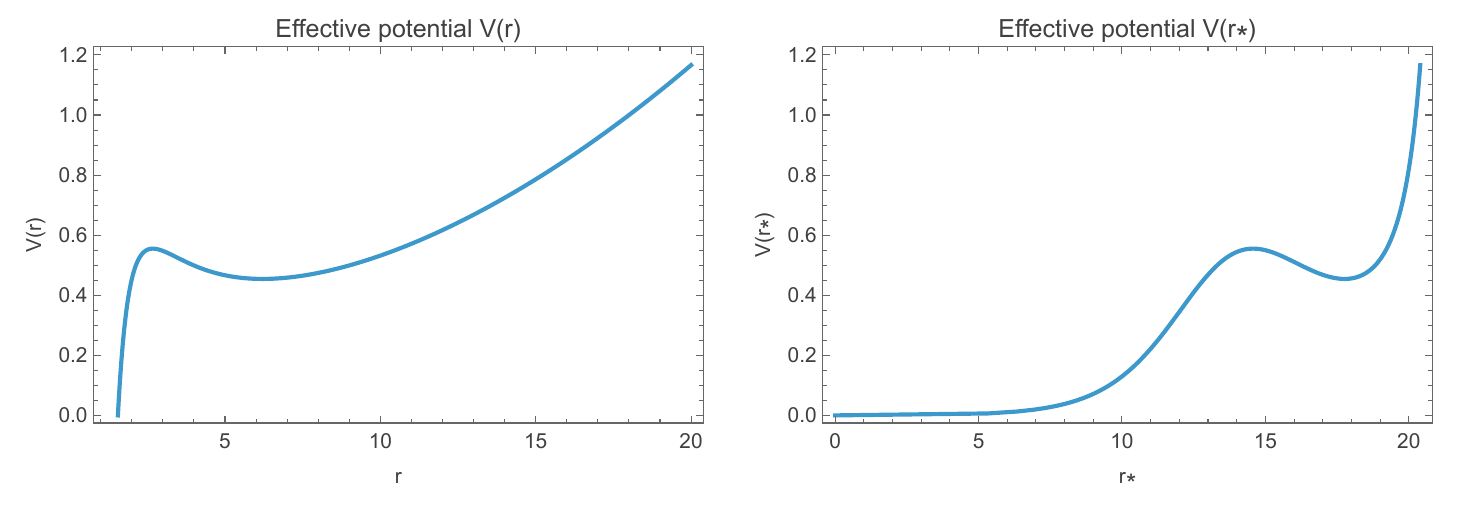} \\[2pt]
{\footnotesize (a) Schwarzschild} &
{\footnotesize (b) $\bar{p}=\bar{q}=0.5$, $\bar{a}=0.005$, $\bar{b}=0.01$} \\[10pt]
\includegraphics[width=0.465\textwidth]{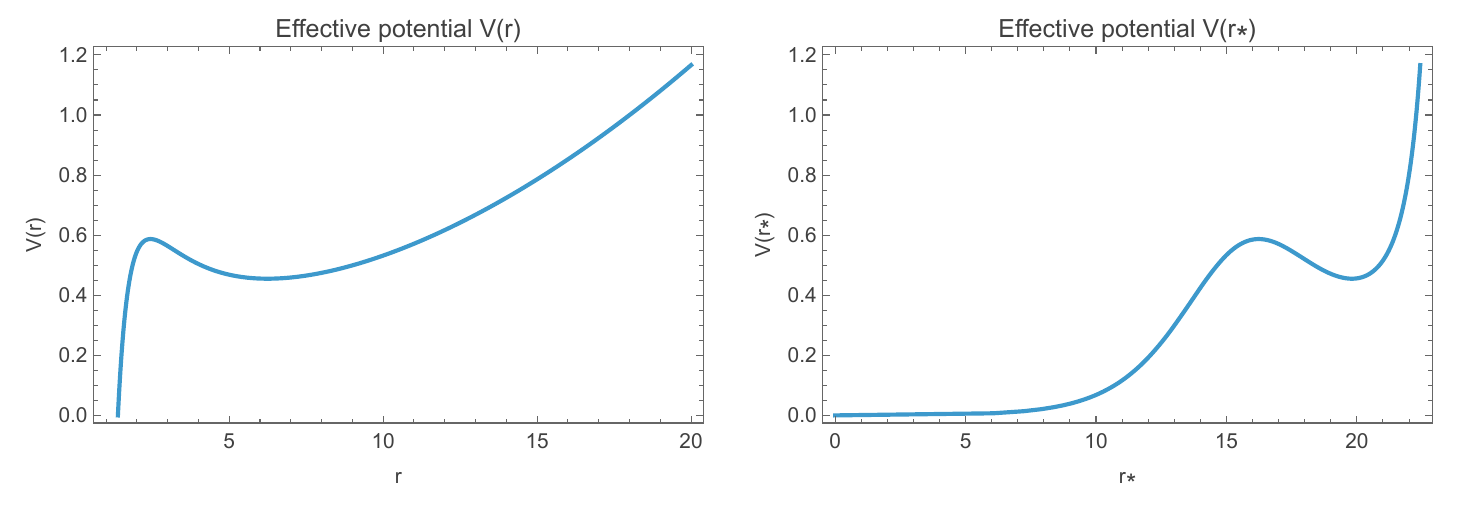} &
\includegraphics[width=0.465\textwidth]{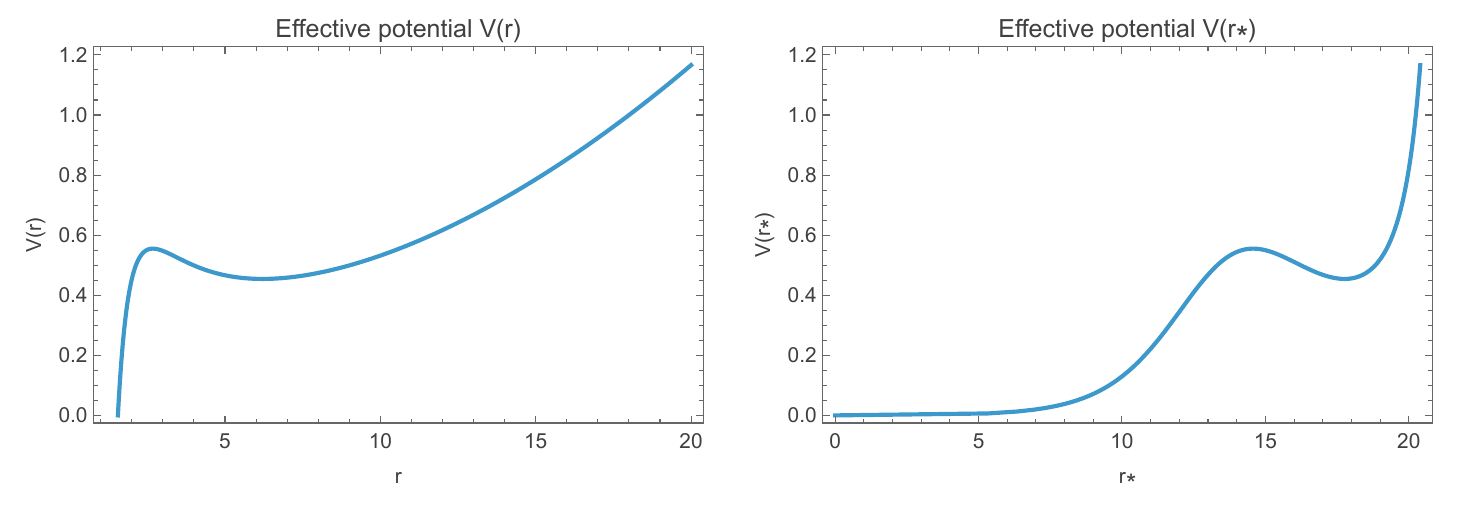} \\[2pt]
{\footnotesize (c) $\bar{p}=0.8$, $\bar{q}=0.3$} &
{\footnotesize (d) $\bar{a}=0.02$, $\bar{b}=0.03$}
\end{tabular}
\caption{Effective potential for the four representative cases discussed in the text, with $\ell=2$. Each panel shows $V(r)$ on the left and $V(r_*)$ on the right. (a) Schwarzschild limit: a single barrier at the photon sphere. (b) Moderate NLED parameters, $\bar{\Lambda}=-0.1$: a small secondary peak appears near $r_*\approx 10$. (c) Larger magnetic charge, $\bar{\Lambda}=-0.1$: the secondary peak is pulled inward and rises relative to the main barrier. (d) Larger couplings, $\bar{\Lambda}=-0.1$: the trapping region between the two peaks widens.}
\label{fig:potentials}
\end{figure*}

Figure~\ref{fig:potentials} collects the four representative cases that will guide the rest of the analysis, with $V(r)$ on the left of each panel and $V(r_*)$ on the right. The Schwarzschild limit (panel a) exhibits a single barrier with its maximum at the photon sphere and offers no trapping region from which echoes could be produced. Once the NLED parameters are switched on (panel b), a second, smaller barrier appears at a larger tortoise coordinate, separated from the main peak by a shallow well. The origin of this secondary structure is the $r^{-6}$ correction in the metric function, which becomes important near the horizon and effectively displaces the near-horizon part of the potential outward. Panels (c) and (d) show how the two peaks respond to further changes in the parameters. Increasing the magnetic charge to $\bar{p}=0.8$ (panel c) pulls the secondary barrier inward and raises it to roughly half the height of the main peak, so that the trapping region becomes narrower and the echoes are expected to arrive sooner. A larger pair of couplings, $\bar{a}=0.02$ and $\bar{b}=0.03$ (panel d), has the opposite effect: the well widens while the secondary barrier remains prominent, which favors larger delays between successive echoes. Both regimes are examined in Sec.~\ref{sub:5}.

\section{Numerical methods}\label{sec. iv}

In this section, a numerical analysis of the time-dependent scalar perturbation in the above metric will be shown. Initially, the time-domain method \ref{subsec:Time-domain} is introduced, followed by the WKB method  \ref{subsec:WKB} for calculating QNMs.
\\

\subsection{Time-domain}\label{subsec:Time-domain}
 
 This subsection introduces a time-domain integration method for calculating field evolution in spacetime.
 \\
 
To solve the Schrödinger-like equation (\ref{Eq 3-5}), we evolve the scalar field in the time domain. We use the finite difference method, starting from an initial Gaussian wave packet. Thus, it is important to discretize the radial wave and effective potential
 \begin{eqnarray}
&& \Psi (t, r_{*}) = \Psi (i \Delta t, j \Delta r_{*}) = \Psi_{i,j}, \nonumber\\ 
&& V(r(r_{*})) =  V(j \Delta r_{*}) = V_{j}.
 \end{eqnarray}
 
 Consequently, one can present the wave-like equation (\ref{Eq 3-5}) as a discretized equation,
 \begin{eqnarray}
 \frac{\Psi_{i, j+1} - 2 \Psi_{i, j} + \Psi_{i, j-1} }{\Delta r_{*}^{2}} - \frac{\Psi_{i+1, j} - 2 \Psi_{i, j} + \Psi_{i-1, j}}{\Delta t^{2}} \nonumber\\ - V_{j} \Psi_{i, j} + \mathcal{O}(\Delta t^{2}) + \mathcal{O} (\Delta r_{*}^{2}) = 0. \nonumber\\
 \end{eqnarray}
 
 As a result, the $\Psi_{i+1, j}$ can be obtained as below,
 \begin{eqnarray}
 \Psi_{i+1, j} = - \Psi_{i-1, j} + \frac{\Delta t^{2}}{\Delta r_{*}^{2}} \big( \Psi_{i, j+1} + \Psi_{i, j-1} \big) \nonumber\\ + \big( 2 - 2 \frac{\Delta t^{2}}{\Delta r_{*}^{2}} - \Delta t^{2} V_{j} \big) \Psi_{i, j}.
 \end{eqnarray}
 
By working in the tortoise coordinate and choosing sufficiently large grid boundaries, we ensure that the signal propagates freely without artificial boundary reflections. In particular, for the AdS simulations in Figs.~\ref{Fig56} and~\ref{Fig7_10}, the right spatial boundary is placed at $r_{*,\mathrm{max}} = 1800$, which guarantees that any wave packet reflected from the numerical outer boundary cannot reach the monitoring point within the evolution window $t \le 4000$. We adopt the initial Gaussian distribution $\Psi(t=0,r_*)=\exp[-(r_*-r_{IW})^2/\sigma^2]$ and fix $\sigma^2=2$, where $r_{IW}$ represents the position of the initial wave packet, and its specific value is adjusted according to the actual situation. In order to meet the von Neumann stability condition, we set the discrete grid $\Delta r_*=0.15$, Figs.~\ref{Fig56} and~\ref{Fig7_10} fix $\Delta t=0.085$; Fig.~\ref{Fig11_16} fixes $\Delta t=0.075$. Clearly, it satisfies the condition of a small ratio $\Delta t/\Delta r_*<1$.
 
\subsection{WKB Method}\label{subsec:WKB}

The QNMs associated with the perturbations of a black hole can be calculated very efficiently using the semi-analytical techniques employing the Wentzel-Kramers-Brillouin (WKB) approximation. The WKB approximation technique, which was introduced into the study of black hole perturbation theory by Schutz and Will \cite{1985ApJ...291L..33S}, is known for its remarkable accuracy and its application to a variety of effective potentials \cite{PhysRevD.35.3621,PhysRevD.35.3632,Konoplya:2003ii}. WKB approximation is especially appropriate in our case since the effective potential of the dyonic NLED black hole described by Eq.~(\ref{Eq3-6}) has the barrier shape.

Starting from the frequency-domain perturbation equation derived in Section~\ref{sec. iii}, Eq.~(\ref{Eq 3-7}),
\begin{eqnarray}
\frac{d^{2} \Psi(\omega, r_{*})}{d r_{*}^{2}} - ( \omega^{2} - V(r)) \Psi(\omega, r_{*}) = 0.
\end{eqnarray}

For the boundary conditions corresponding to ingoing waves only at the horizon ($r_*\to -\infty$) and outgoing waves only at spatial infinity ($r_*\to +\infty$), we look for the quasinormal modes $\omega_n$ as eigenvalues of this boundary value problem.

In the WKB method, we consider the perturbation equation as a one-dimensional scattering problem. When $\omega^{2}$ is close to the top of the potential, we are able to match WKB solutions in the classically allowed region on either side of the barrier. The quasinormal frequencies are found from the implicit equation~\cite{PhysRevD.35.3621,Konoplya:2003ii},
\begin{equation}
\frac{\omega^2 - V_0}{\sqrt{-2V_0''}} - \sum_{j=2}^k \Lambda_j = n + \frac{1}{2},\quad n=0,1,2,\dots,
\end{equation}

\noindent where $V_{0}$ represents the maximum value of the effective potential, $V_{0}^{''}$ is the second derivative of the potential at the maximum, and $\Lambda_j$ represents corrections of order $2j$ depending on higher-order derivatives of the potential. Here, the overtone number $n$ corresponds to the fundamental tone ($n = 0$) and higher overtones.

For our calculations, we use the 6th-order approximation of the WKB approach suggested by Konoplya~\cite{Konoplya:2003ii}, which gives very good results in a broad range of parameters. The frequency has the following explicit form:
\begin{equation}
\omega^2 = \left[V_0 + \sqrt{-2V_0''}\,\Lambda_{\text{WKB}}\right] - i\left(n+\frac{1}{2}\right)\sqrt{-2V_0''}\,(1+\Omega),
\end{equation}

\noindent where $\Lambda_{\text{WKB}}$ and $\Omega$ are complex quantities depending on the potential and its derivatives up to the 12th order at the maximum. The exact formulas for $\Lambda_{\text{WKB}}$ and $\Omega$ are presented in Refs.~\cite{Konoplya:2003ii, Konoplya:2019hlu}.

To increase the precision of the WKB approach, especially for small multipole numbers $\ell$, the Pad\'e averaging method developed by Matyjasek and Opala~\cite{Matyjasek:2020bzc} can be used. It provides the construction of the Pad\'e approximants based on WKB expansion series, which gives improved convergence and better estimation of errors. This method has proven to be very useful for many black hole spacetimes, including regular black holes and those with quantum corrections~\cite{Konoplya:2019hlu, Dubinsky:2025nxv}.

For the considered dyonic NLED black hole, the effective potential is described by a complicated dependence on the parameters $(p,q,a,b,\Lambda)$. The double-peak behavior arising for some parameter values calls for an additional investigation, since the WKB formula assumes a single barrier. However, in the case when the two peaks are separated, and the frequency is sufficiently high, one can obtain reasonable results for the fundamental modes using the WKB formula \cite{Konoplya:2019hlu}. In the case when the peaks trap modes and generate echoes, the WKB technique should be supplemented with extra considerations, including the amplitudes of reflection and transmission between the barriers~\cite{Liu:2020qia}.

In the eikonal approximation ($\ell \gg 1$), the quasinormal frequencies of a static and spherically symmetric black hole can be expressed through the parameters of the unstable null geodesics~\cite{Cardoso:2008bp}. The frequency in this approximation has the following form
\begin{equation}
\omega_{\ell\gg1} \approx \ell\,\Omega_{\mathrm{ph}} - i\left(n+\frac{1}{2}\right)|\lambda_{\mathrm{ph}}|,
\end{equation}

\noindent where $\Omega_{\mathrm{ph}}$ is the angular frequency at the photon sphere and $\lambda_{\mathrm{ph}}$ is the Lyapunov exponent which describes the instability of circular orbits. Such a relation gives a valuable test of the consistency of our numerical results and helps to relate the QNM spectrum to the underlying geometry.

In our numerical calculations, we employ the publicly available Mathematica package which calculates quasinormal modes using the 6th-order WKB method together with the Pad\'e averaging~\cite{Konoplya:2019hlu}. For that, one needs to supply the package with the effective potential $V(r)$ and its derivatives calculated at the point where it has a maximum. We perform these calculations numerically for every combination of parameters.

\section{Echoes and Quasi Normal Mode}\label{sub:5}

\subsection{Time delay of echoes}

In our case, the echo pulse arises from the trapping of the wave in a confined region between the two peaks of the effective potential (or between the main photon-sphere peak and the outer AdS potential wall when $\Lambda < 0$). The time interval between two consecutive echoes is the round-trip travel time of the wave across this trapping cavity.

As mentioned earlier, the echo pulse in our case is produced by the massless scalar or gravitational wave trapped in the region between the two peaks of the effective potential. Part of the wave packet after the ringdown process gets reflected several times between the two peaks, creating a sequence of echo pulses. The time interval between two consecutive echoes, $\Delta t_{\text{echo}}$, thus depends mainly on the round-trip time of the wave packet traveling between the two peaks.

The coordinate time taken by a null ray to travel between two radii
$r_{\rm main\,peak}$ and $r_{\rm wall}$ in the static spherically
symmetric spacetime is given by

\begin{equation}
\Delta t_{\rm echo}
= 2\left(r_{*(\rm wall)} - r_{*(\rm main\,peak)}\right)
= 2\int_{r_{\rm main\,peak}}^{r_{\rm wall}} \frac{dr}{f(r)},
\label{echo}
\end{equation}

where $f(r)$ is the metric function given by Eq.~(\ref{f-full}) and
the tortoise coordinate transformation $dr_{*} = dr/f(r)$ has been
used. Here $r_{\rm main\,peak}$ denotes the position of the main peak
of the effective potential $V(r)$, and $r_{\rm wall}$ denotes the
location of the outer reflecting boundary of the potential well. For
$\Lambda \neq 0$, this outer boundary is the AdS/dS conformal
boundary. For $\Lambda = 0$, the outer reflecting barrier is the
secondary (NLED-induced) peak of the effective potential, so
$r_{\rm wall}$ is the radial position of that secondary peak. In both
cases the wave packet is trapped between $r_{\rm main\,peak}$ and
$r_{\rm wall}$, and the round-trip travel time between them gives the
echo delay.

For convenience in plotting the echoes in Sec.~\ref{Echos}, we fix the
position of the main peak at $r_{*(\rm main\,peak)} = 0$. Equation
(\ref{echo}) can then be rewritten as

\begin{equation}
\Delta t_{\rm echo} = 2\left|r_{*(\rm wall)}\right|.
\end{equation}

This approximation has been frequently used in the literature to estimate the delays of echoes \cite{Cardoso:2016oxy,Liu:2020qia}; its accuracy is expected to be high for well-separated peaks, where the potential barrier between them is high enough.

It is necessary to stress that this estimate, based on free propagation and ignoring the frequency dependence of the reflection and transmission coefficients, is quite simple and can only be considered a rough approximation.  For a more accurate description of the process of propagation of the field between the peaks, one should calculate the reflection and transmission coefficients in the double-barrier potential, which can be done using a transfer-matrix method, for example \cite{Cardoso:2016oxy}.  However, the geometric-optics approximation is already enough to capture the scaling of $\Delta t_{\text{echo}}$ with respect to black hole parameters, which is relevant for observations.  We will link this time delay to the QNMs in the next subsection.

\subsection{QNMs and Echoes}\label{Echos}

When the NLED coupling constants $a,b$ are small, the metric function $f(r)$ includes $f(r)_{\text{RN(A)ds}}$ (Reissner-Nordstr\"om–(A)dS) and the nonlinear correction term. When the magnetic charge is equal to the electric charge at first order in the couplings $a$,$b$, the nonlinear term approaches $-8bp^4/(5r^6)$ \cite{Croney:2025cue}, 
\begin{eqnarray}
f(r)=f(r)_{\text{RN(A)ds}}-\frac{8bp^4}{5r^6},
\label{frr}
\end{eqnarray}

\noindent and it will significantly modify the geometric structure at the event horizon of the black hole.

For scalar perturbations, the fundamental mode of the Schwarzschild BH is $\omega_{0}\sim 0.3737-0.08896i$ and the fundamental mode of the Reissner--Nordstr\"om BH is $\omega_{0}\sim 0.4152-0.09012i$. When we increase the coupling constants, the height of the effective potential peak of NLED becomes higher, and its width becomes narrower, resulting in a higher oscillation frequency and a faster attenuation of its QNMs. We list how the NLED black hole influences the fundamental QNMs in Table \ref{tab:qnm}.

\begin{table*}[htbp]
\centering
\caption{Fundamental quasinormal frequencies (\(\ell=2\)) for various black hole configurations.}
\label{tab:qnm}
\begin{tabular}{lcc}
\hline
Configuration & \(\operatorname{Re}(\omega)\) & \(\operatorname{Im}(\omega)\) \\
\hline
Schwarzschild (\(\bar{p}=\bar{q}=\bar{a}=\bar{b}=\bar{\Lambda}=0\))       & 0.3737 & \(-0.08896\) \\
RN (\(\bar{p}=\bar{q}=0.5,\ \bar{a}=\bar{b}=\bar{\Lambda}=0\))                & 0.4152 & \(-0.09012\) \\
NLED (small) (\(\bar{p}=\bar{q}=0.5,\ \bar{a}=0.005,\ \bar{b}=0.01,\ \bar{\Lambda}=-0.1\)) & 0.4238 & \(-0.09145\) \\
NLED (large \(p\)) (\(\bar{p}=0.8,\ \bar{q}=0.3,\ \bar{a}=0.005,\ \bar{b}=0.01,\ \bar{\Lambda}=-0.1\)) & 0.4301 & \(-0.09278\) \\
NLED (strong) (\(\bar{p}=\bar{q}=0.5,\ \bar{a}=0.02,\ \bar{b}=0.03,\ \bar{\Lambda}=-0.1\)) & 0.4415 & \(-0.09420\) \\
\hline
\end{tabular}
\end{table*}

Our time-domain simulations of the scalar field show the development of the echo pattern in the cases where the effective potential has a double-peak structure. We study the echoes of black holes in both asymptotically flat and non-flat spacetimes by varying the parameters of the black hole.

\textbf{Black-hole echoes in flat spacetime $(\Lambda =0)$:} In the flat-spacetime background [see Fig.~\ref{Fig11_16}(a,b)], we identified the position of the sub-peak, detected the black-hole echo, and placed the wave packet within the potential-well region in order to enhance the echo intensity.

\begin{figure*}[!t]
\centering
{(a) }\includegraphics[width=0.4\linewidth]{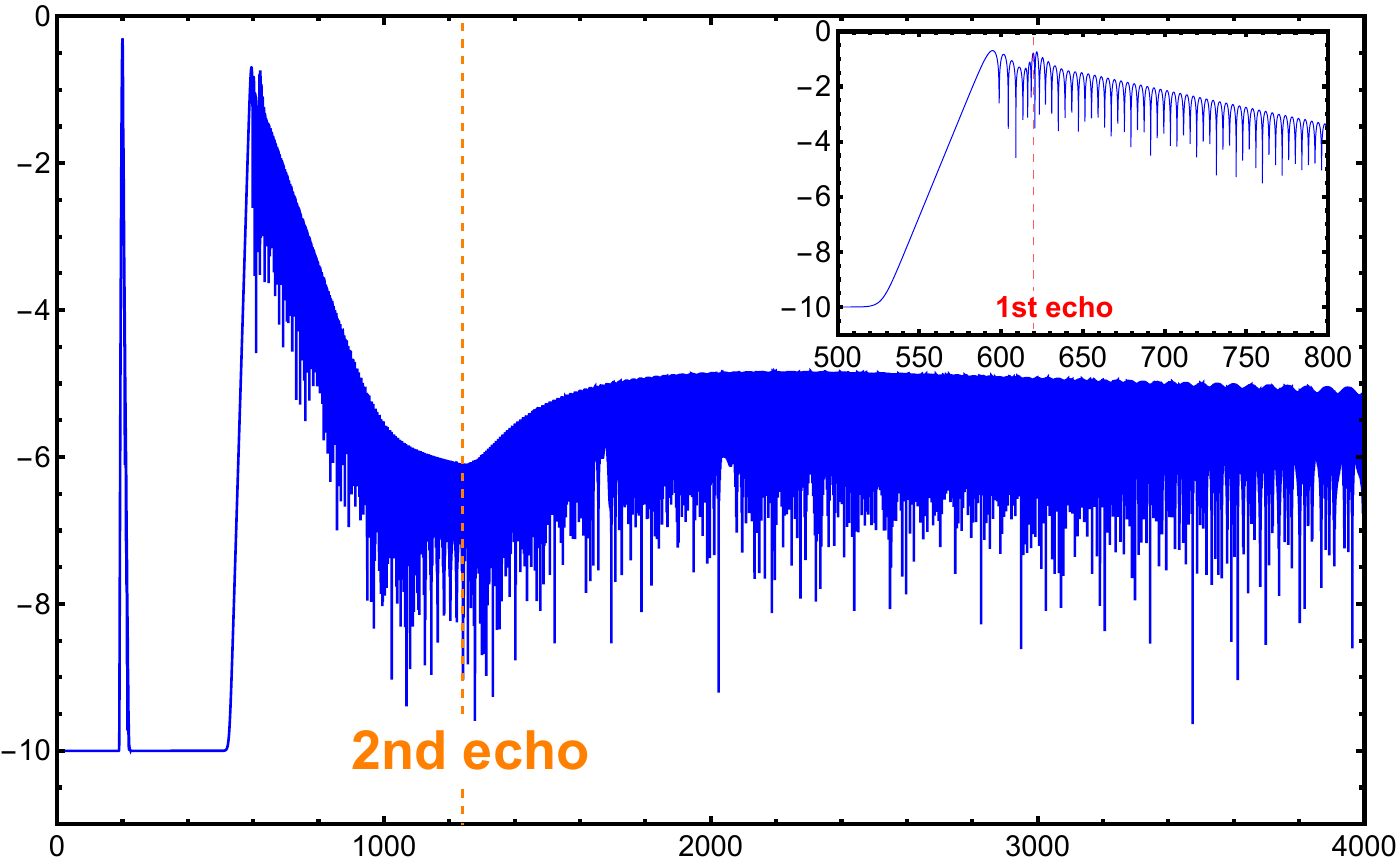}
{(b) }\includegraphics[width=0.4\linewidth]{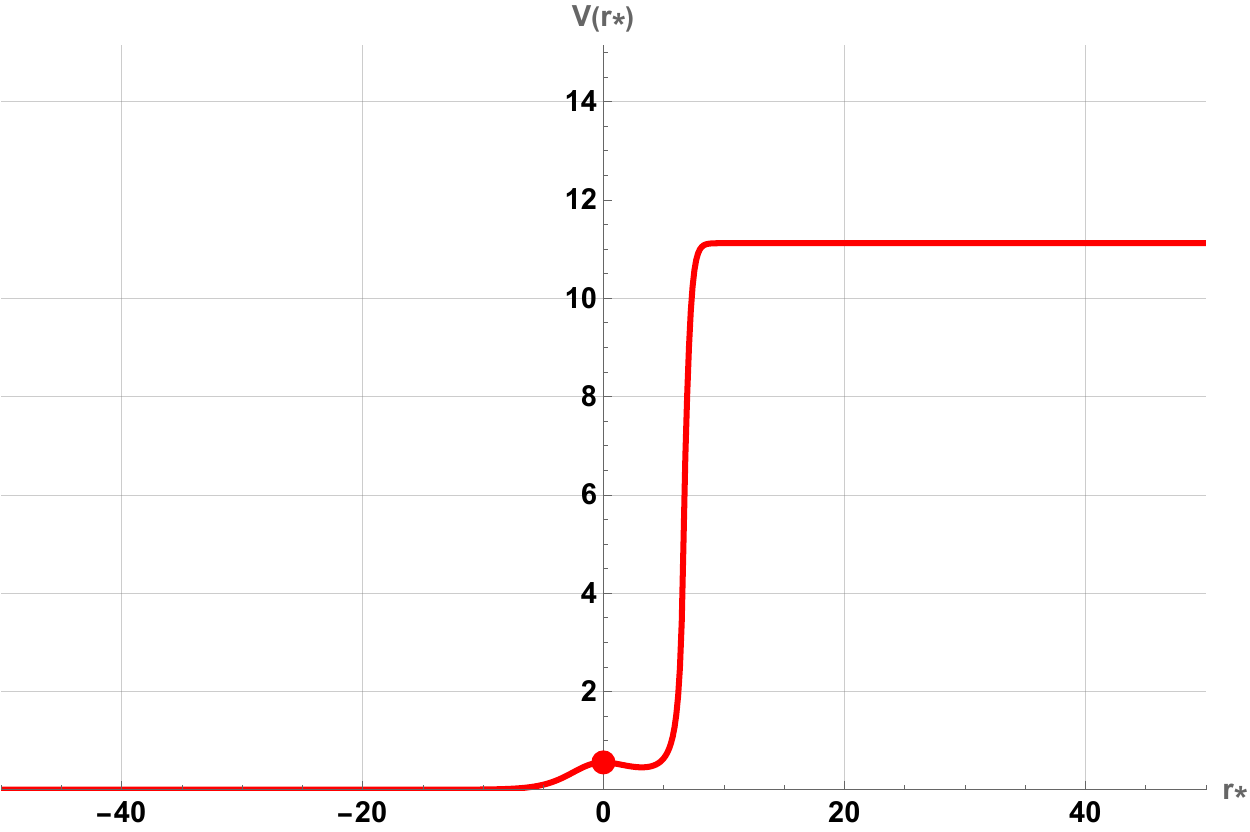}
\caption{The waveform and effective potential for the most general case of the dyonic black hole in NLED with scalar field mode $\ell=2$. The parameters are $\bar{p}=0.5$, $\bar{q}=0.5$, $\bar{a}=0.05$, $\bar{b}=0.05$, and $\bar{\Lambda}=-0.1$.}
\label{Fig56}
\end{figure*}

\begin{figure*}[!t]
\centering
\begin{tabular}{@{}c@{\hspace{2pt}}c@{}}
\includegraphics[width=0.4\linewidth]{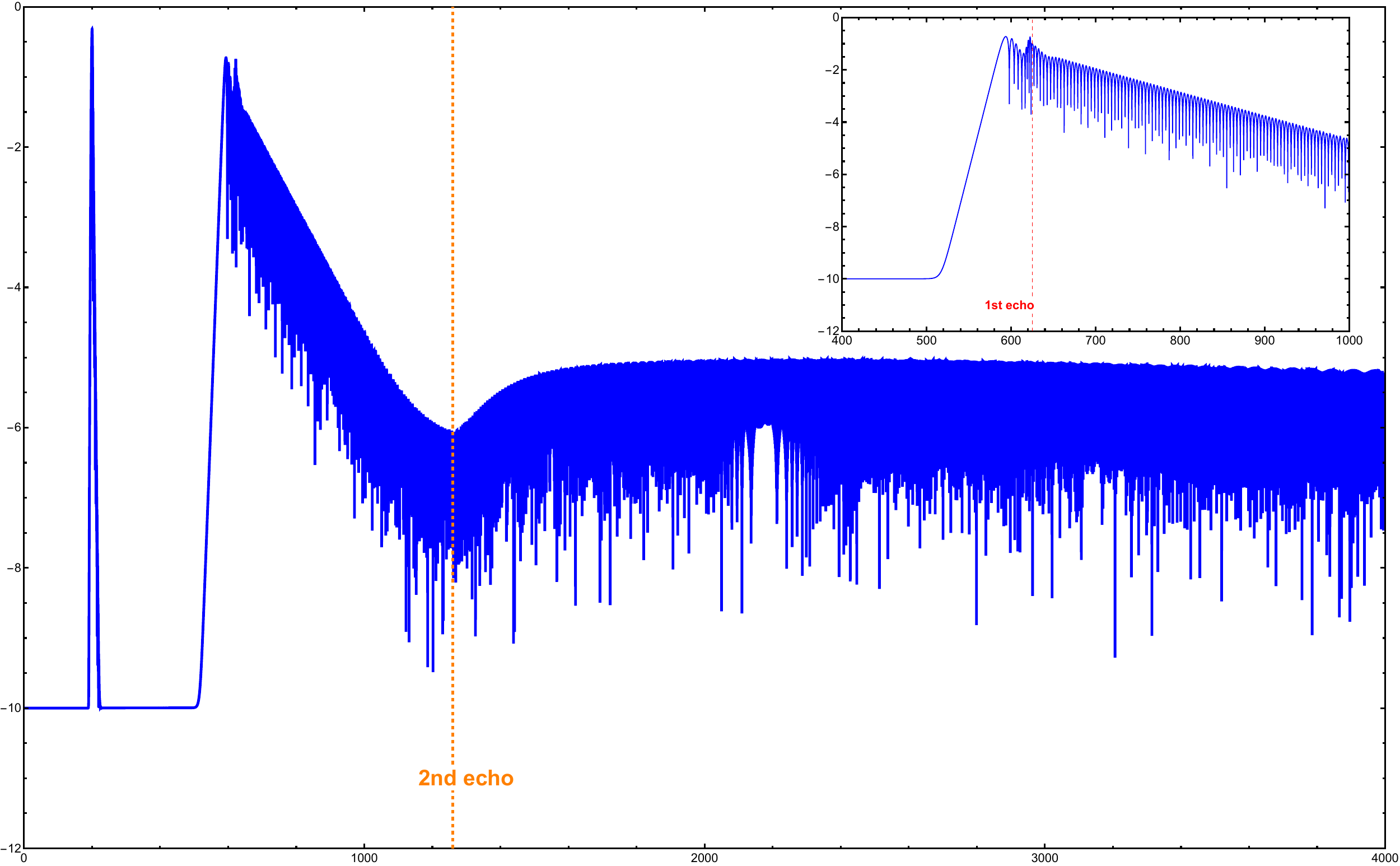} &
\includegraphics[width=0.4\linewidth]{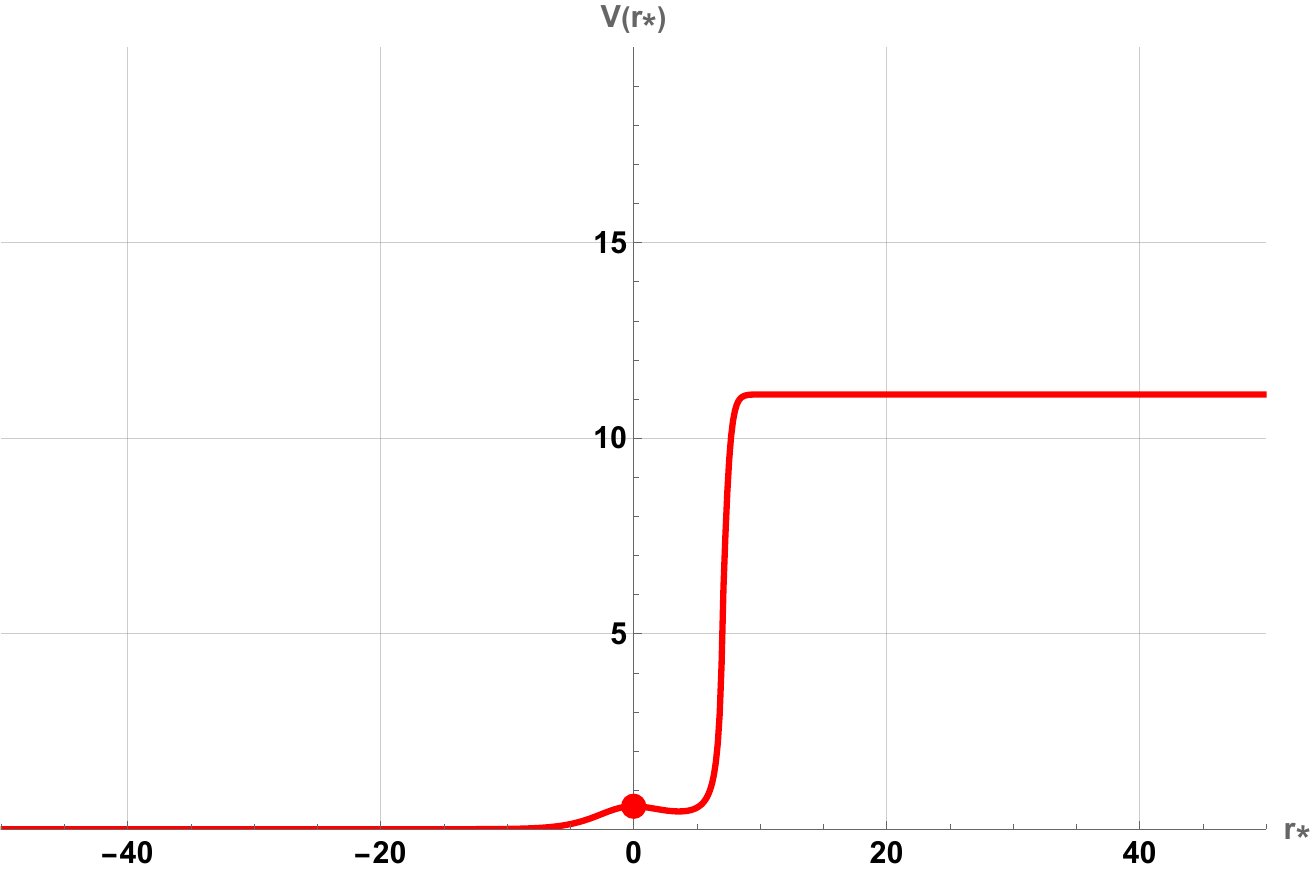} \\[2pt]
{\footnotesize (a)} & {\footnotesize (b)} \\[10pt]
\includegraphics[width=0.4\linewidth]{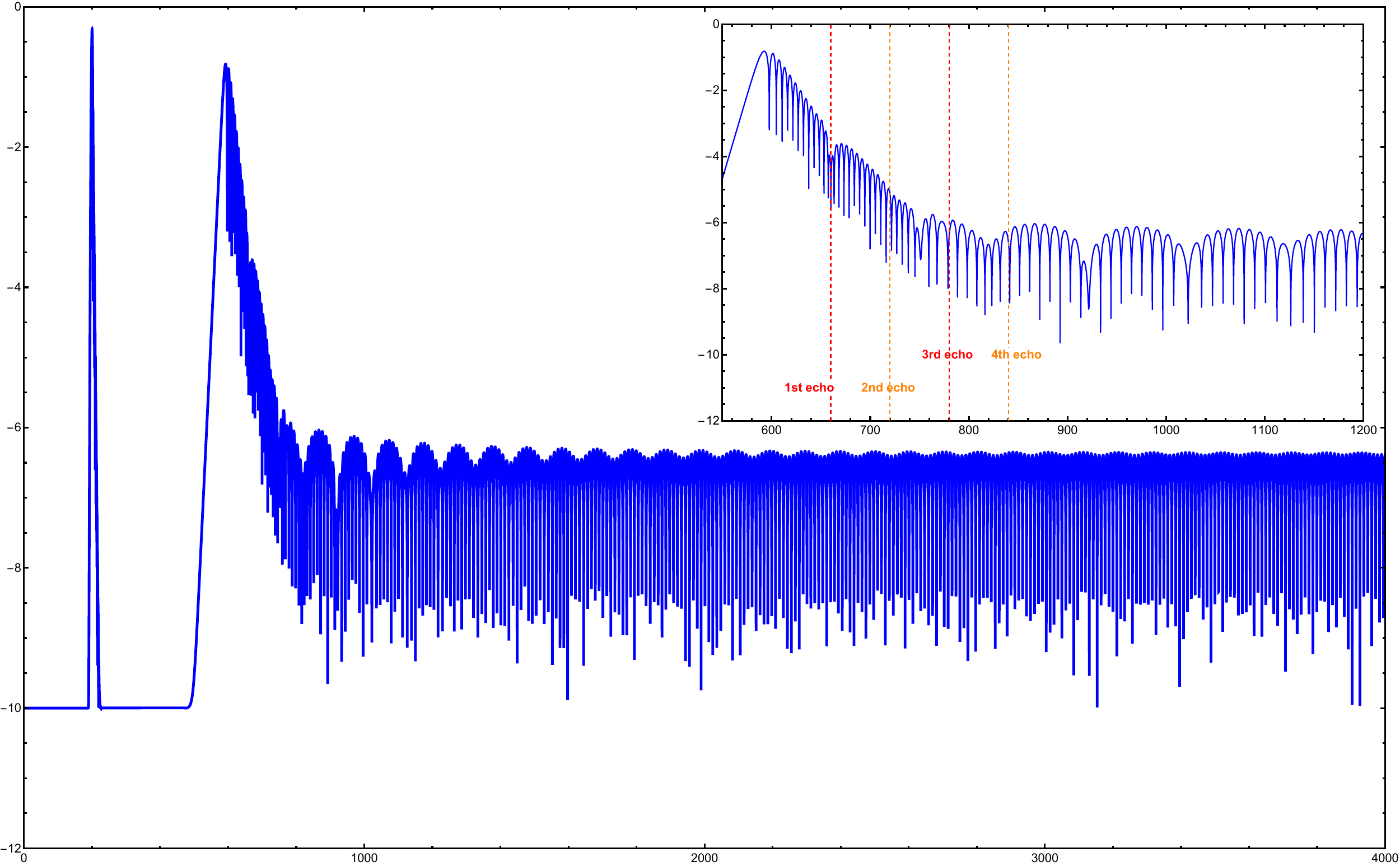} &
\includegraphics[width=0.4\linewidth]{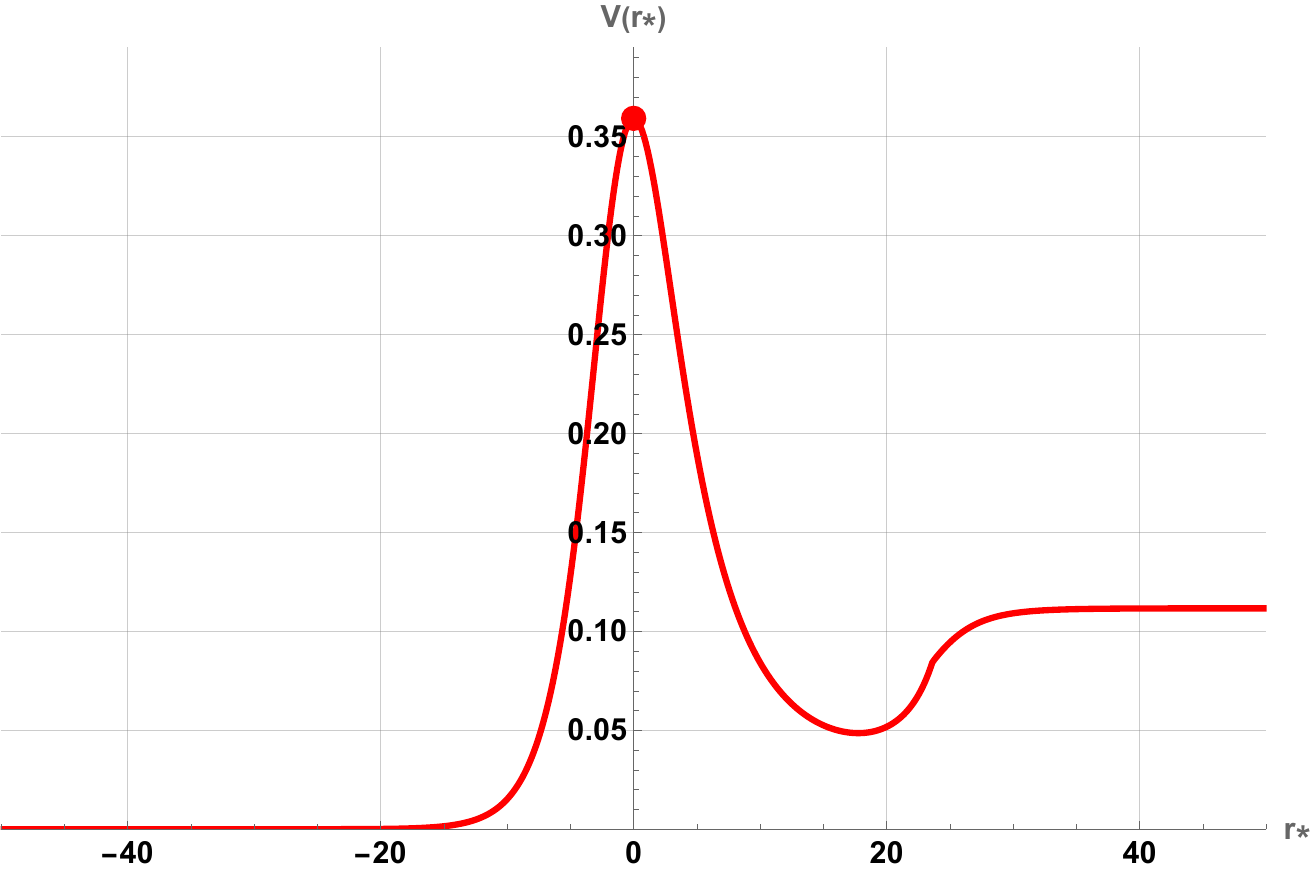} \\[2pt]
{\footnotesize (c)} & {\footnotesize (d)}
\end{tabular}
\caption{Waveforms and effective potentials for two additional dyonic NLED configurations with $\ell=2$. Top row (a,b): $\bar{p}=0.3$, $\bar{q}=0.8$, $\bar{a}=0.005$, $\bar{b}=0.01$, $\bar{\Lambda}=-0.1$. Bottom row (c,d): $\bar{p}=0.8$, $\bar{q}=0.3$, $\bar{a}=0.005$, $\bar{b}=0.01$, $\bar{\Lambda}=-0.01$. The left column shows the waveforms and the right column the effective potentials.}
\label{Fig7_10}
\end{figure*}

\begin{figure*}[!t]
\centering
\begin{tabular}{@{}c@{\hspace{2pt}}c@{}}
\includegraphics[width=0.4\linewidth]{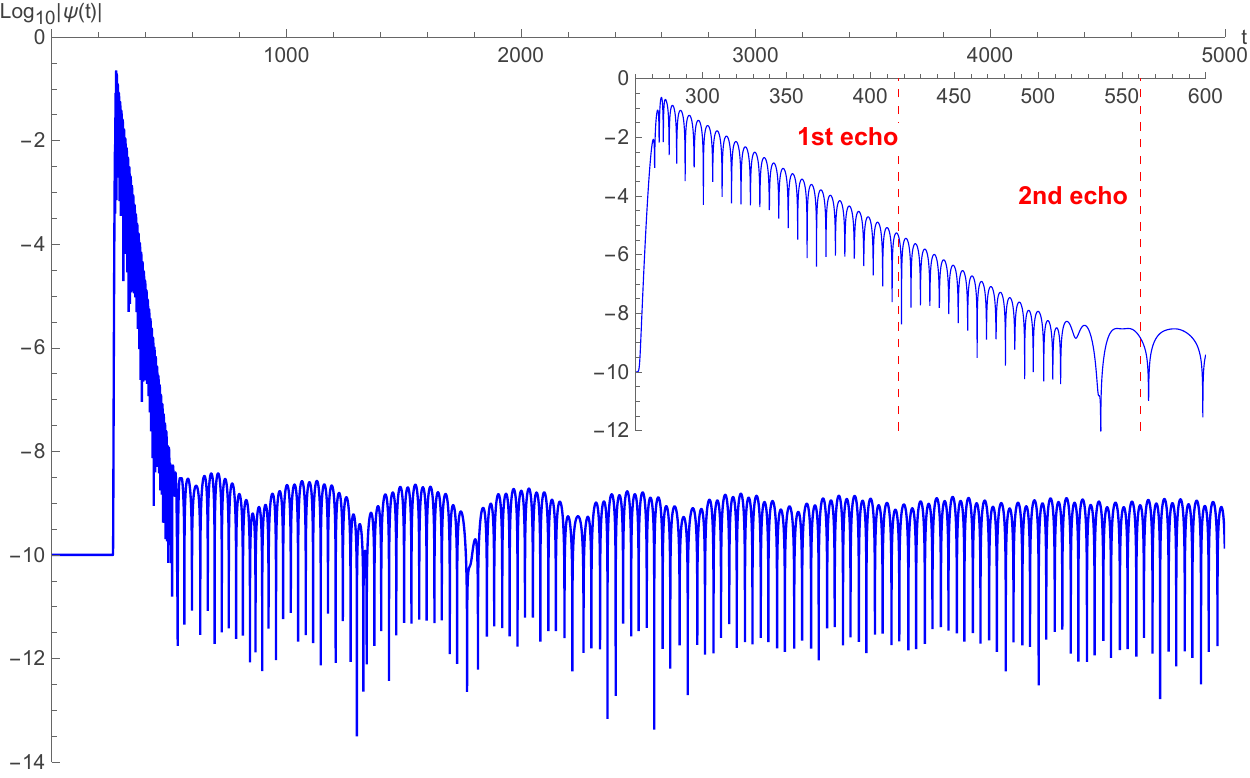} &
\includegraphics[width=0.4\linewidth]{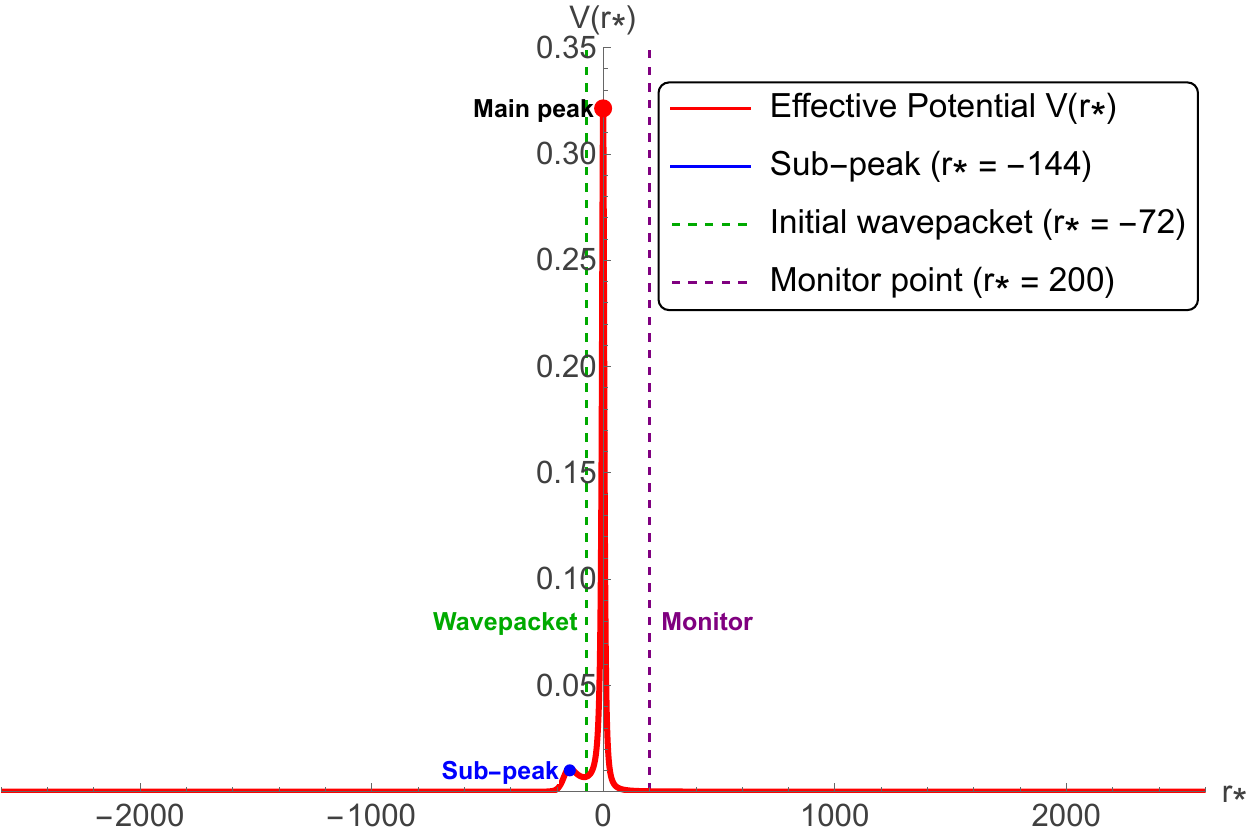} \\[2pt]
{\footnotesize (a) $\bar{\Lambda}=0$} & {\footnotesize (b)} \\[10pt]
\includegraphics[width=0.4\linewidth]{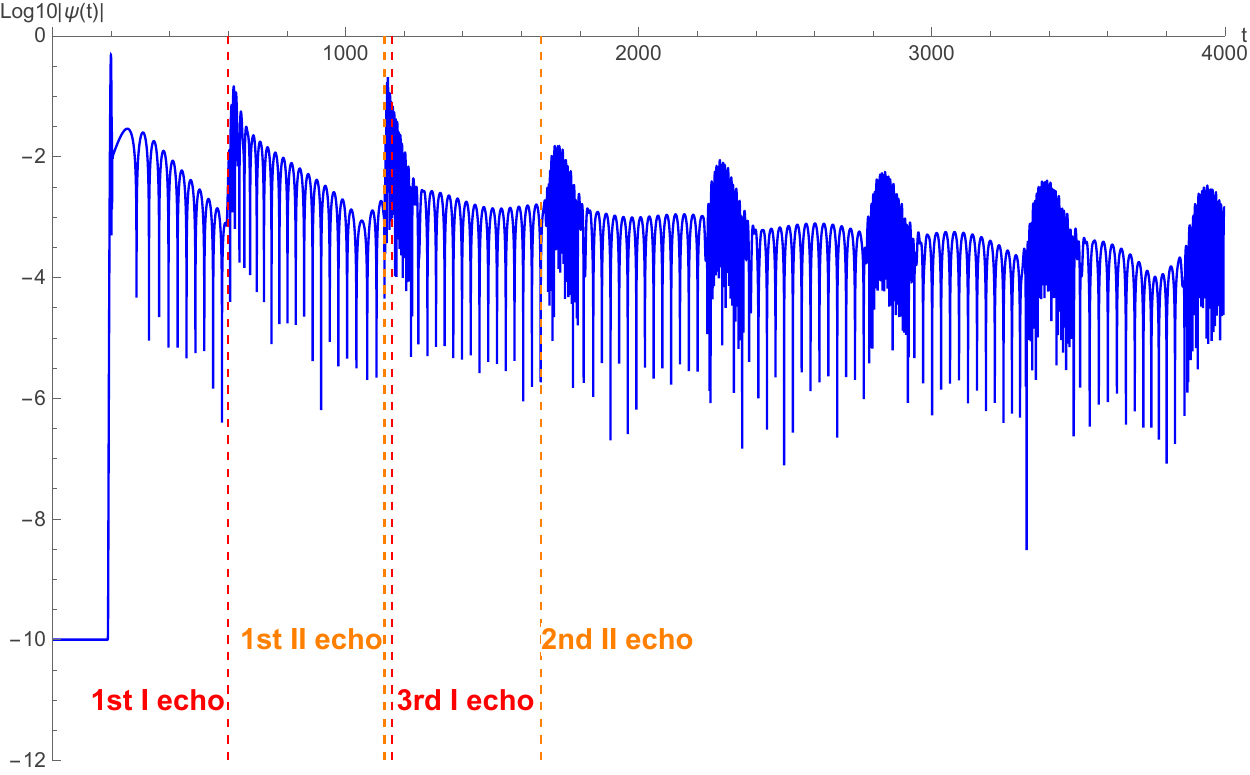} &
\includegraphics[width=0.4\linewidth]{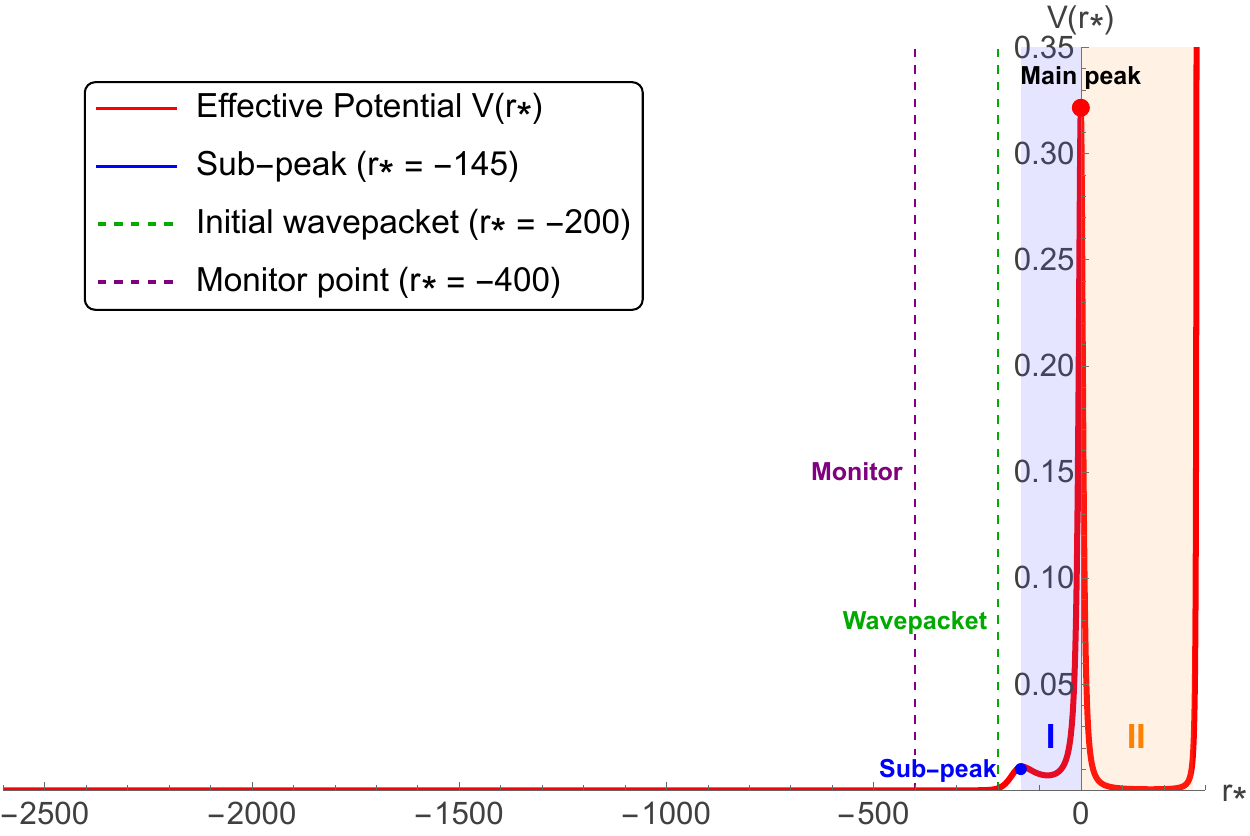} \\[2pt]
{\footnotesize (c) $\bar{\Lambda}=-0.0001$} & {\footnotesize (d)} \\[10pt]
\includegraphics[width=0.4\linewidth]{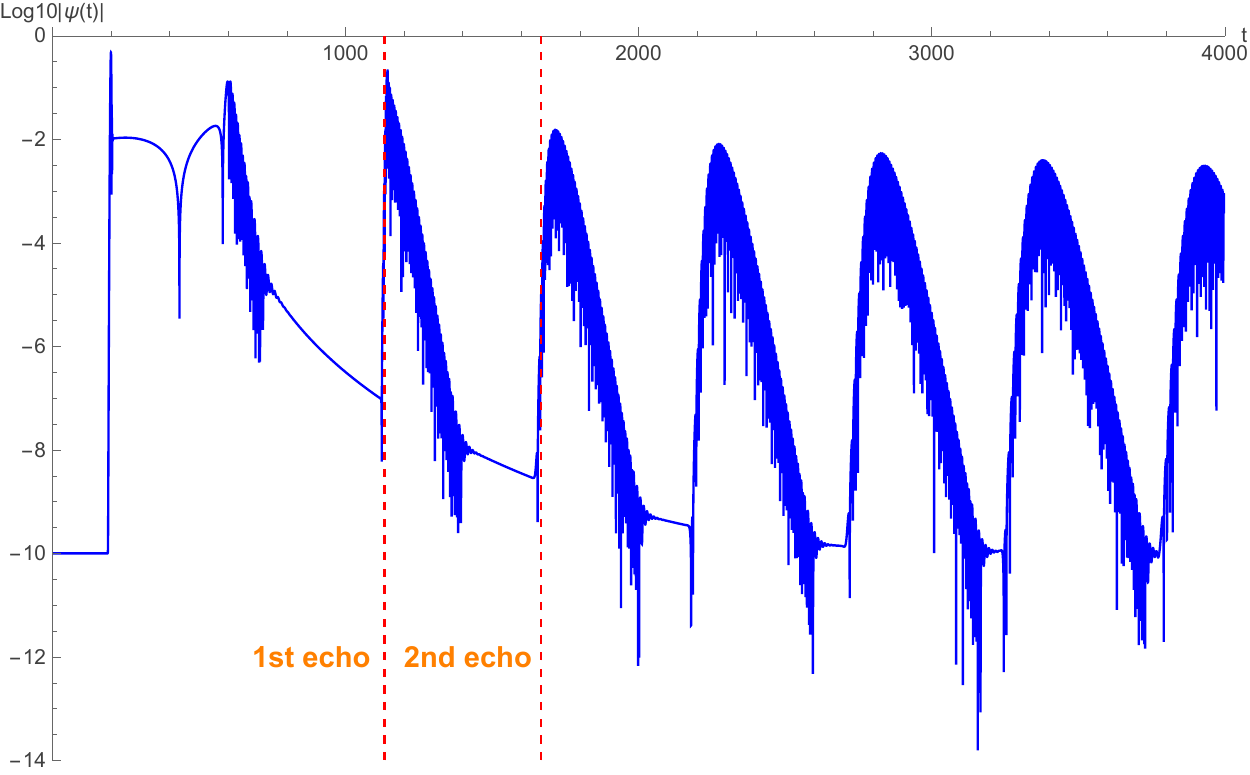} &
\includegraphics[width=0.4\linewidth]{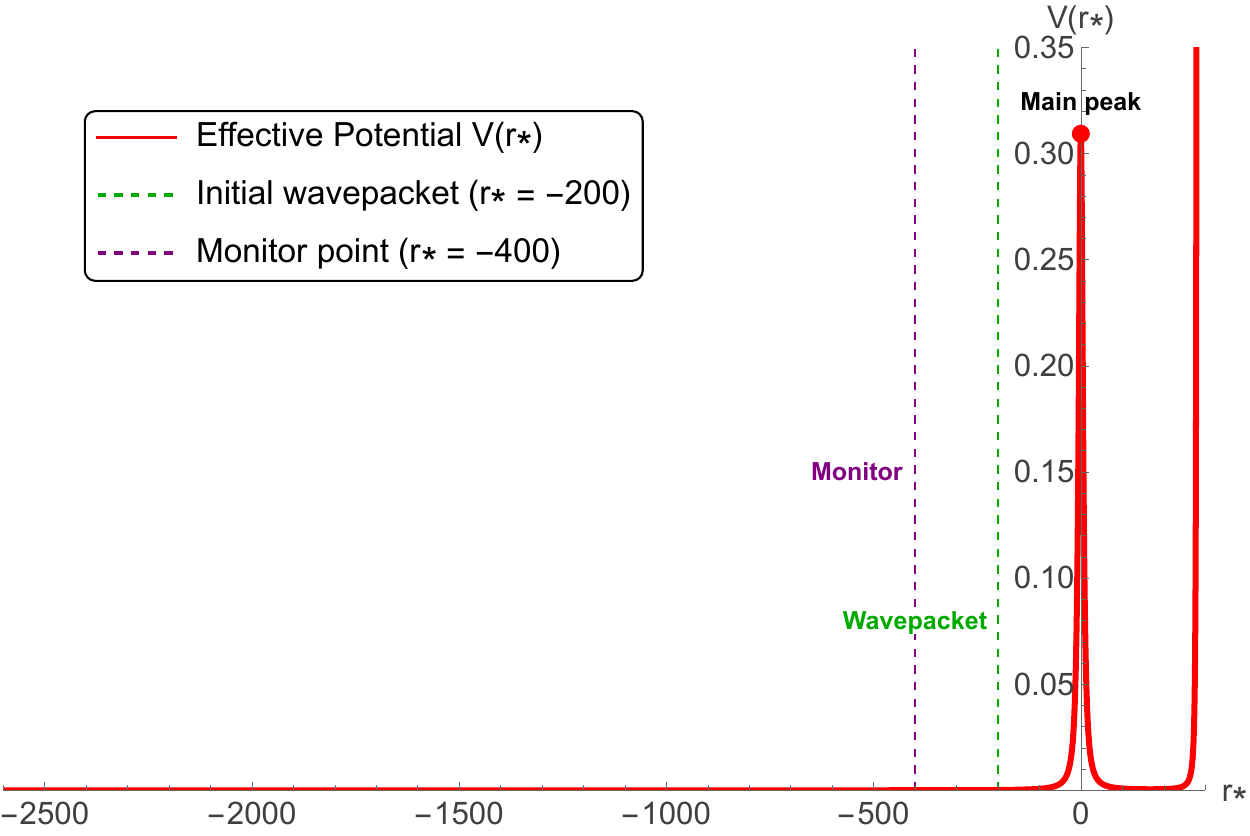} \\[2pt]
{\footnotesize (e) Schwarzschild--AdS} & {\footnotesize (f)}
\end{tabular}
\caption{Waveforms and effective potentials for the magnetic NLED configurations with $\ell=2$. All panels share $\bar{p}=1.02$, $\bar{q}=0$, $\bar{a}=0.076$, $\bar{b}=0$, except panels (e,f), which show the Schwarzschild--AdS reference with $\bar{p}=1$, $\bar{q}=\bar{a}=\bar{b}=0$. Panels (a,b): flat spacetime, $\bar{\Lambda}=0$. Panels (c,d): near-flat, $\bar{\Lambda}=-0.0001$. Panels (e,f): Schwarzschild--AdS, $\bar{\Lambda}=-0.0001$. The left column shows the waveforms and the right column the effective potentials. In the potential panels, "Wavepacket" marks the initial position of the packet and "Monitor" the location of the fixed monitoring point. Vertical dashed lines in the waveforms denote qualitative arrival markers for Type~I (inner well between the main and secondary peaks, region~I) and Type~II (outer AdS-barrier reflections, region~II) echoes.}
\label{Fig11_16}
\end{figure*}

\textbf{AdS echoes $(\Lambda < 0)$:} Figures~\ref{Fig56} and~\ref{Fig7_10} show the time-domain simulations for the AdS backgrounds. In these configurations, the effective potential consists of the main photon-sphere barrier followed by a shallow potential well and an outer AdS potential wall (step), as seen in Fig.~\ref{Fig56}(b) and Fig.~\ref{Fig7_10}(b,d). In the NLED-AdS case, the second peak/step in the echo structure is induced by the AdS asymptotics; moreover, because the outer AdS barrier is not an infinitely high isolating wall, partial reflection and transmission occur continuously as the wave propagates outward, producing a sustained train of subsequent oscillations after the initial ringdown. Notably, although Fig.~\ref{Fig56}(a) and Fig.~\ref{Fig7_10}(a) share the same cosmological constant ($\bar{\Lambda}=-0.1$) and exhibit a similar overall envelope, their different charge and coupling parameters ($\bar{p},\bar{q},\bar{a},\bar{b}$) modify the near-horizon trapping region such that Fig.~\ref{Fig56}(a) develops a flatter, plateau-like segment prior to the arrival of the first echo compared to Fig.~\ref{Fig7_10}(a). In Fig.~\ref{Fig11_16}(c)--(f), where the metric is instead that of Eq.~(\ref{frr}) and the spacetime approaches the asymptotically flat limit $(\Lambda \to 0)$, the conformal boundary and the secondary NLED barrier each produce a distinct echo train, so that two sets of echoes are visible.

In Figs.~\ref{Fig56}--\ref{Fig11_16}, the dashed vertical lines mark the successive echo arrivals identified in the time-domain waveforms. Specifically, the labels \emph{Type~I} and \emph{Type~II} distinguish the two reflection channels illustrated in Fig.~\ref{Fig11_16}(d): Type~I echoes correspond to modes trapped and reflecting back and forth within the inner potential well between the main photon-sphere peak and the NLED-induced secondary peak (region~I), whereas Type~II echoes arise from reflections off the outer AdS barrier (region~II). Their approximate arrival times follow from the round-trip tortoise-coordinate distances between the initial wave-packet position, the potential peaks, and the outer boundary.

To relate the scalar-field results to a real gravitational-wave signal, one uses the relation between the field and the strain obtained in Sec.~\ref{Sec6A}, $h_{22}(t) \propto \Psi_{22}(t,r_{\rm obs})/r_{\rm obs}$. All the temporal information of the echo pattern is preserved by this transformation. The detection of such an echo pattern would allow us to probe the strong-field regime modified by NLED.

It is important to emphasize that the mechanism producing the echoes is not restricted to the extreme values of the couplings. At $\bar{a}=0.005$ and $\bar{p}=0.5$, where the couplings lie at the edge of the perturbative window, and the charges lie a factor of $2.5$ above it, the effective potential already develops a second peak, as shown in Fig.~\ref{fig:potentials}(b). The corresponding echo signal is weaker and arrives at a slightly different time delay, but its existence does not depend on the strong-field set. The parameters of Fig.~\ref{Fig11_16} are used in the SNR analysis of Sec.~\ref{Sec6B} because they make the echo train clearly visible in the time-domain simulation; at moderate couplings the echoes have a much smaller amplitude and are correspondingly harder to resolve numerically.

\FloatBarrier

\section{Detectability and Signal-to-Noise Ratio}\label{sub:6}
 
\subsection{From Scalar Perturbations to Gravitational Wave Strain}\label{Sec6A}

While we have been examining the scalar perturbation field as a model study, the gravitational wave strain signal $h(t)$ recorded by the detector can be connected with the radiative Weyl scalar $\psi_4$ as
\begin{equation}
\psi_4 = \frac{\partial^2}{\partial t^2} (h_+ - i h_\times) = \ddot{h}(t).
\end{equation}

For a given $(\ell,m)$ mode, the strain $h_{\ell m}(t)$ is obtained from the master function $\Psi_{\ell m}(t,r)$ evaluated at the chosen monitor point $r_{\rm obs}$:
\begin{equation}
h_{\ell m}(t) = \mathcal{N}_{\ell} \, \frac{\Psi_{\ell m}(t, r_{\rm obs})}{r_{\rm obs}},
\end{equation}
 
 \noindent where $\mathcal{N}_{\ell}$ is the normalization constant, depending on the parity of the perturbation. For the axial (Regge-Wheeler) perturbation, $\mathcal{N}_{\ell} = 1/\sqrt{2}$, whereas for the polar (Zerilli) perturbation, $\mathcal{N}_{\ell} = 1/\sqrt{(\ell-1)\ell(\ell+1)(\ell+2)}$. Thus, for the dominant quadrupole ($\ell = 2$) mode, the strain is proportional to $\Psi_{22}(t, r_{\rm obs})/r_{\rm obs}$.

To obtain the gravitational wave signal, we extract the $\Psi_{22}(t, r_{\rm obs})$ evolution from our time-domain simulation at the chosen monitor point in the tortoise coordinate and use the formula to calculate the gravitational waveform $h_{22}(t)$. Thus, the time delays and echo structure in $\Psi_{22}$ become directly translated into the gravitational wave strain. 

We then adopt $h_{22}(t) = \Psi_{22}(t, r_{\rm obs}) / r_{\rm obs}$, up to a normalization constant, which can be chosen to match the peak amplitude to a representative binary merger event. Such a simple transformation is motivated by the independence of the echo time delays and relative amplitudes from the normalization constant.

We emphasize that the absolute amplitude of the scalar-field proxy is not physically calibrated; it depends on the initial conditions of the simulation. The strain waveforms presented here should therefore be interpreted as templates for the temporal structure of the echo signal, rather than absolute predictions.

\subsection{Signal-to-Noise Ratio Results}\label{Sec6B}

\begin{figure}[h]
\centering
\includegraphics[width=\columnwidth]{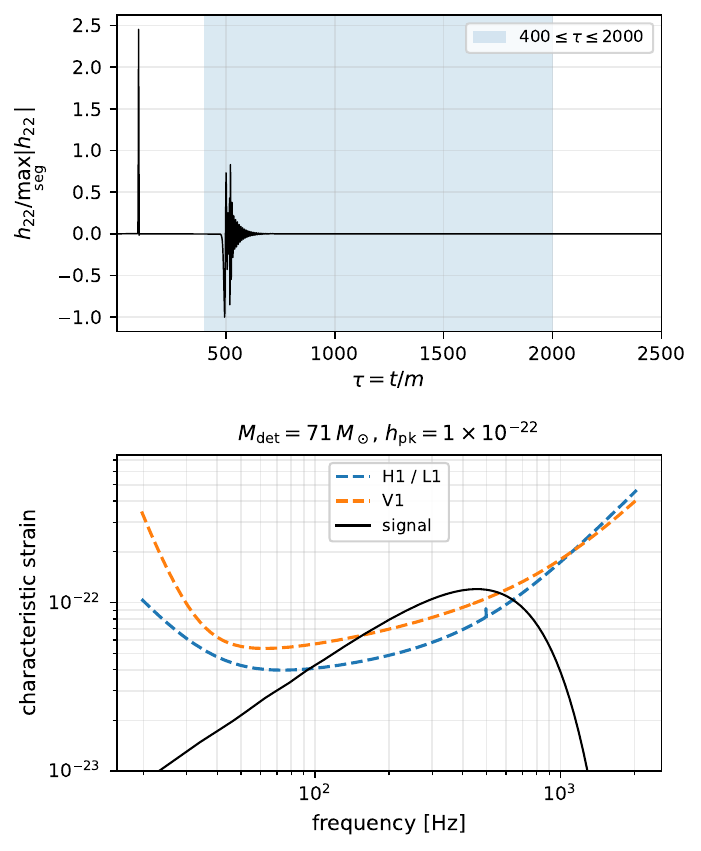}
\caption{Time- and frequency-domain waveforms used in the SNR calculation.
Upper panel: $h_{22}$ normalized by the maximum absolute amplitude in the shaded segment $400\leq\tau\leq2000$, with $\tau=t/m$.
Lower panel: Characteristic strain of this segment after rescaling, for $M_{\rm det}=71\,M_\odot$ and $h_{\rm pk}=10^{-22}$, compared with the design noise curves $\sqrt{fS_n(f)}$.}
\label{fig:snr-diagnostics}
\end{figure}

\begin{figure}[h]
\centering
\includegraphics[width=\columnwidth]{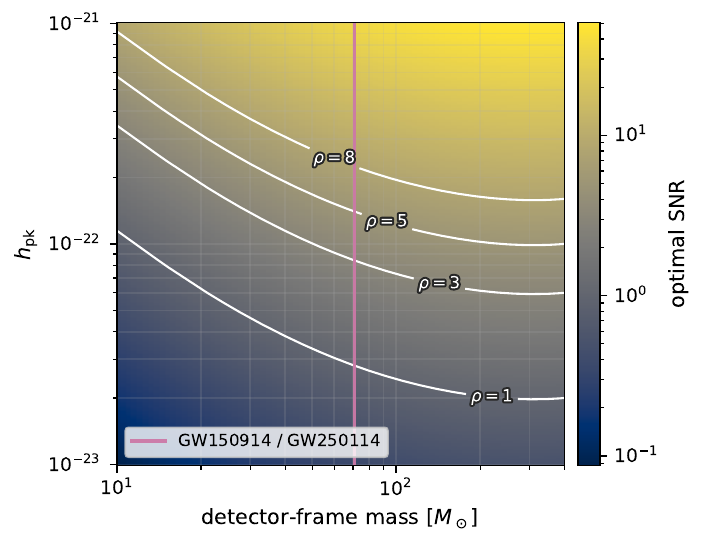}
\caption{Idealized optimal H1--L1--V1 network SNR for the segment shown in Fig.~\ref{fig:snr-diagnostics}, as a function of detector-frame mass and segment peak strain $h_{\rm pk}$.
The vertical line marks the reference mass $M_{\rm det}=71\,M_\odot$ adopted for comparison with GW150914/GW250114-like systems.
The mass and SNR values serve as reference scales with the assumed $h_{\rm pk}$ value, rather than event measurements or detection thresholds.}
\label{fig:echo-network-snr}
\end{figure}

From the waveform $h_{22}$ introduced above, we select the segment $400\leq\tau\leq2000$, where $\tau=t/m$ is the dimensionless time and $m$ is the background mass in units $G=c=1$.
This segment contains the ringdown response near $\tau\simeq495$ and the subsequent late-time structure, as shown in Fig.~\ref{fig:snr-diagnostics}.
To evaluate its optimal SNR, we set the overall normalization by the peak strain within this segment while retaining the numerical waveform shape.

The representative configuration used here has $\ell=2$, $\bar{p}=\bar{q}=0.5$, $\bar{a}=0.03$, $\bar{b}=0.05$, and $\bar{\Lambda}=-0.1$, with all parameters expressed in the $m=1$ convention.
These dimensionless parameters remain fixed throughout the SNR calculation.
The numerical grid covers $-3000\leq r_*/m\leq30$, with $\Delta(r_*/m)=0.15$ and time step $\Delta\tau=0.085$.
The initial Gaussian packet is centered at $r_*/m=-200$ with width $1$, and the response is sampled at $r_{*,\rm obs}/m=-299.85$, corresponding to $r_{\rm obs}/m\simeq1.55394$.

For a detector-frame mass $M_{\rm det}$, the time coordinate becomes
\begin{equation}
t = \tau M_{\rm det},
\label{eq:echo-mass-scaling}
\end{equation}

\noindent and the rescaled segment with peak strain $h_{\rm pk}$ is
\begin{equation}
h_{\rm seg}(t)=
h_{\rm pk}\frac{h_{22}(\tau)}{\displaystyle\max_{\rm seg}|h_{22}(\tau)|},
\label{eq:echo-peak-strain}
\end{equation}

\noindent where the maximum is taken over the selected interval.

We evaluate the SNR for the LIGO Hanford (H1), LIGO Livingston (L1), and Virgo (V1) detectors using the one-sided noise power spectral densities (PSDs) provided by LALSuite~\cite{lalsuite}: \texttt{aLIGO175MpcT1800545} for H1 and L1, and \texttt{AdVO4T1800545} for V1.
For detector $D$, the noise-weighted inner product is
\begin{equation}
(x|y)_D \equiv 4\,\mathrm{Re}\int_0^{\infty}
\frac{\widetilde{x}^{*}(f)\widetilde{y}(f)}{S_{n,D}(f)}\,\mathrm{d}f,
\label{eq:echo-inner-product}
\end{equation}

\noindent where $S_{n,D}$ is the detector PSD.
The optimal SNR of the rescaled signal $h$ is given by $\rho_D^2=(h|h)_D$.
For independent detector noise, the network SNR is
\begin{equation}
\rho_{\rm net}=\sqrt{\rho_{\rm H1}^2+\rho_{\rm L1}^2+\rho_{\rm V1}^2}.
\label{eq:echo-network-snr}
\end{equation}

We use the same input strain in all three detectors, so H1 and L1 have identical individual SNRs.
Fig.~\ref{fig:snr-diagnostics} compares the characteristic strain of the selected waveform, $h_c(f)=2f|\widetilde h(f)|$, with the detector noise curves expressed in characteristic-strain units, $h_{n,D}(f)=\sqrt{fS_{n,D}(f)}$.

We evaluate masses over $10\leq M_{\rm det}/M_{\odot}\leq400$ and amplitudes over $10^{-23}\leq h_{\rm pk}\leq10^{-21}$.
The resulting network SNR is shown in Fig.~\ref{fig:echo-network-snr}.
At fixed mass, the SNR scales linearly with $h_{\rm pk}$.

The observed peak strains of GW150914 and GW250114 are of order $10^{-21}$~\cite{LIGOScientific:2025rid}.
If echo amplitudes reach an appreciable fraction of these observed peaks, Fig.~\ref{fig:echo-network-snr} indicates that signals at the resulting strain scale can still yield appreciable network SNRs for the waveform considered here.
Improved strain sensitivity in future detectors would further increase these SNRs and enhance the prospects for detecting or constraining weaker echoes.

 \
 
\section{Conclusion}\label{sec:7}

In this paper, we have investigated the gravitational wave echoes produced by a static, spherically symmetric dyonic black hole in Einstein gravity coupled to NLED. This model introduces a characteristic $r^{-6}$ term in the metric function, which significantly modifies the geometry near the horizon. Our main result is that, for parameter sets where the $r^{-6}$ correction is substantial near the horizon, the effective potential develops a double-peak structure in the tortoise coordinate (or a photon-sphere barrier coupled with an outer AdS potential wall in asymptotically AdS spacetimes), and this trapping geometry produces a distinct echo train in the post-ringdown waveform.

We provided a geometrical estimation for the time delay between echoes, which depends strongly on the black hole parameters and agrees well with the numerical time-domain results. Furthermore, by applying the 6th-order WKB approximation, we calculated the fundamental QNMs for these configurations, establishing a connection between the spectral properties and the echo structure.

For scalar-field perturbations in the flat-spacetime background, the choice $(\bar{p}=1.02, \bar{a}=0.076, \bar{q}=\bar{b}=0)$ produces a double-peak effective potential. In the AdS backgrounds, the conformal boundary and the secondary barrier each produce a distinct echo train. Our time-domain simulations clearly reveal the emergence of repeated echo pulses following the main ringdown signal.

To assess the observational potential, we mapped the scalar perturbations to the gravitational wave strain $h_{22}(t)$ and evaluated the optimal SNR for the LIGO Hanford, LIGO Livingston, and Virgo detector network using realistic noise power spectral densities. Our results indicate that, within a specific range of detector-frame masses $(10-400)M_{\odot}$ and peak strains $(10^{-23}-10^{-21})$, the echo signal can yield appreciable network SNRs for the considered waveform. Within this strain range, the echo signal may be accessible to current and next-generation detectors, with the lower end of the range requiring the improved sensitivity expected from future observatories. These results should be understood within the effective framework introduced in Sec.~\ref{sec. ii}: the parameter sets used here lie outside the strict perturbative window, and the echo waveforms should therefore be read as templates for the temporal structure of the signal rather than as absolute predictions.

Our findings suggest that the presence of NLED corrections could leave a distinct, detectable imprint on the ringdown of binary black hole mergers, providing a novel pathway to test strong-field gravity near the horizon. Future work will involve extending the analysis to full gravitational perturbations, developing a more precise transfer-matrix formalism to account for the frequency-dependent reflection and transmission coefficients, and performing rigorous parameter estimation using matched filtering on realistic waveforms. A more systematic survey of the parameter space, including the full range of charges and couplings for which the truncated theory is under control, would allow the echo amplitude to be mapped as a function of $(\bar{p},\bar{a})$ and clarify how far the effect extends into the perturbative regime.

\section*{Acknowledgements}
This work is supported by the National Natural Science Foundation of China (Nos. 12675133).

\bibliography{refs}

\end{document}